\documentclass[reprint,superscriptaddress,prd,nofootinbib,preprintnumbers,floatfix]{revtex4-1}

\usepackage{latexsym,amsfonts,bm}
\usepackage{xspace}
\usepackage{graphicx}
\usepackage{microtype}
\usepackage{amsmath}
\usepackage{amssymb}
\usepackage{mathtools}
\usepackage{amsthm}
\usepackage{booktabs}
\usepackage{xcolor}
\usepackage[shortlabels]{enumitem}
\usepackage[normalem]{ulem}

\usepackage{hyperref}
\hypersetup{colorlinks=true,citecolor=blue}
\usepackage[capitalize]{cleveref}
\Crefname{appendix}{Appendix}{Appendices}
\crefname{appendix}{Appendix}{Appendices}

\usepackage{subcaption}
\usepackage{tikz}
\usetikzlibrary{arrows.meta,positioning,decorations.pathreplacing,calc}

\usepackage{physics}

\newtheorem{theorem}{Theorem}
\newtheorem{lemma}[theorem]{Lemma}
\newtheorem{proposition}[theorem]{Proposition}
\newtheorem{corollary}[theorem]{Corollary}

\providecommand{\uone}{\ensuremath{\mathrm{U}(1)}\xspace}
\providecommand{\sutwo}{\ensuremath{\mathrm{SU}(2)}\xspace}
\providecommand{\suthree}{\ensuremath{\mathrm{SU}(3)}\xspace}
\providecommand{\GT}{\mathrm{SU}(3)/T^2}
\providecommand{\Cas}{C_2}

\providecommand{\Y}{\mathcal{Y}}

\providecommand{\alc}{\mathcal{F}}
\providecommand{\gridM}{F_M}
\providecommand{\labM}{\Lambda_M}
\providecommand{\Sfun}{S}
\providecommand{\RME}{\mathcal{M}}

\providecommand{\EL}{\hat E_L}
\providecommand{\ER}{\hat E_R}

\renewcommand{\Tr}{\operatorname{Tr}}

\renewcommand{\dd}{\mathrm{d}}

\newcommand{\cg}[2]{\bigl\langle #1\,\big|\,#2\bigr\rangle}
\providecommand{\nn}{\nonumber}

\graphicspath{{figs/}}

\begin{document}
\title{\boldmath Mixed electric-magnetic basis for Hamiltonian \texorpdfstring{\suthree}{SU(3)} simulations}
\author{Irian D'Andrea}
\email{irian@berkeley.edu}
\affiliation{Physics Division, Lawrence Berkeley National Laboratory, Berkeley, CA 94720, USA}
\affiliation{Department of Physics, University of California, Berkeley, Berkeley, CA 94720, USA}
\author{Dorota M. Grabowska}
\email{grabow@uw.edu}
\affiliation{InQubator for Quantum Simulation (IQuS), Department of Physics, University of Washington, Seattle, WA 98195, USA}
\author{Christian W. Bauer}
\email{cwbauer@lbl.gov}
\affiliation{Physics Division, Lawrence Berkeley National Laboratory, Berkeley, CA 94720, USA}
\affiliation{Department of Physics, University of California, Berkeley, Berkeley, CA 94720, USA}
\preprint{IQuS@UW-21-141}
\date{\today}

\begin{abstract}
Hamiltonian lattice simulations of non-Abelian gauge theories near the continuum limit require resolving low-energy wave functions which have appreciable support over a large number of electric eigenstates. 
Consequently, conventional electric basis truncations become increasingly inefficient at weak coupling.
The origin of this difficulty is the localization of the wave function near the identity element of the gauge group.
To this end, we generalize the mixed basis construction for \(\mathrm{SU}(2)\) to \(\mathrm{SU}(3)\) lattice gauge theory, combining continuous magnetic coordinates with discrete electric quantum numbers.
For an arbitrary number of lattice sites, we derive closed-form matrix elements of the magnetic loop operator, the left and right electric fields, and the electric Casimir.
We construct and study a family of truncated Hamiltonians for the one-plaquette problem.
With an adaptive sampling grid and 36 basis states, the relative ground-state energy error remains below \(10^{-6}\) at every sampled bare coupling in the range \(0.001\leq g\leq1.5\), and below \(10^{-8}\) for \(g\leq0.3\).
\end{abstract}
\maketitle

\begin{figure*}[!t]
\centering
\includegraphics[width=\textwidth]{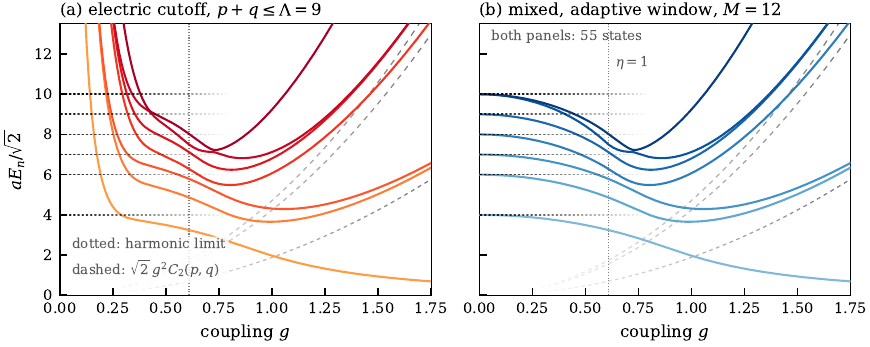}
\caption{ Spectrum as a function of coupling for the one-plaquette Hamiltonian obtained from two different truncations of the same Hilbert space dimension, $55$. Left: Electric irrep truncation $p+q\leq \Lambda=9$. Right: this work's truncation, developed in~\cref{sec:oneplaq}. Horizontal dotted lines: the analytic weak-coupling solution~\cref{eq:harmonic}. Dashed asymptotes: the analytic strong-coupling solution $E_{(p,q)}=\frac{2g^2}{a} C_2(p,q)$, where $C_2(p,q)$ is the quadratic Casimir of the irrep $(p,q)$. The dotted vertical line marks $g=1/c$, above which the sampling grid covers the full alcove ($\eta=1$) and the two truncations are identical. As is the case elsewhere in this work, the adopted window constant~\cref{eq:cval} is $c = 0.475 \sqrt{M}$. Line colors purely help the eye distinguish nearby lines and carry no meaning.}
\label{fig:motivation}
\end{figure*}

\section{Introduction}
\label{sec:intro}
Quantum computing capabilities are advancing rapidly~\cite{Preskill:2018jim}.
Improvements to gate fidelities, coherence times, qubit counts and error-correction strategies are allowing ever deeper and more complex circuits to be reliably executed~\cite{Bluvstein:2023zmt,GoogleQuantumAIandCollaborators:2024efv}.
At scale, quantum computers enable simulations of lattice gauge theories (LGTs)~\cite{Feynman:1981tf,Lloyd:1996aai,Byrnes:2005qx,Jordan:2012xnu,Jordan:2011ci,Banuls:2019bmf,Zohar:2021nyc,Klco:2021lap,Bauer:2022hpo,DiMeglio:2023nsa,Bauer:2023qgm}, with no sign problem associated with real-time dynamics~\cite{Martinez:2016yna,Klco:2018kyo,Surace:2019dtp,Yang:2020yer,Bauer:2021gup,Zhou:2021kdl,Nguyen:2021hyk,ARahman:2022tkr,Nagano:2023uaq,Farrell:2024fit,Hayata:2024fnh,Schuhmacher:2025ehh,Davoudi:2025rdv,Halimeh:2025vvp,Froland:2025bqf,Bauer:2026rvd,Varikuti:2026kvb} or finite baryon-density physics~\cite{Yamamoto:2021vxp,Hidaka:2024zkd,Than:2024zaj}. These are the regimes that have so far not been amenable to Euclidean Markov-Chain Monte-Carlo (MCMC) algorithms due to sign-type problems~\cite{Troyer:2004ge,deForcrand:2009zkb,Alexandru:2020wrj,Nagata:2021ugx,Aarts:2026uiu}.

If one wants to encode a lattice gauge theory on a quantum computer, the first of many challenges is that the state space of the gauge field is infinite dimensional, even at a single link of the lattice, while any computing architecture has finite resources. 
Therefore, one must construct a finite-dimensional approximation to the target theory, a process generally called truncation, or sometimes digitization when it refers to replacing a continuously-valued field with a discretely-sampled version. 
While many choices of truncation exist, all generally lead to some loss of information, accuracy, or properties compared to the target theory.
\suthree Yang--Mills theory and QCD are asymptotically free~\cite{Gross:1973id,Politzer:1973fx}.
In taking the continuum limit, one sends the lattice spacing $a$ to zero while the bare coupling $g(a)$ is tuned to reproduce long-distance observables, and asymptotic freedom implies that $g(a)$ tends to zero in this limit.
The continuum limit is a weak-coupling limit, and it is therefore useful to ask how a truncation scheme performs as $g$ goes to zero.

The most common choice truncates each link in the electric (irrep) basis~\cite{Kogut:1974ag,Byrnes:2005qx,Banuls:2017ena,Klco:2019evd,Ciavarella:2021nmj,Kan:2021xfc,Balaji:2025afl,Balaji:2025yua}.
In this basis the electric Hamiltonian is diagonal, and the cutoff commutes with Gauss's law, although the truncated link operator is no longer unitary.
Several formulations keep some key properties of the irrep basis but change the variables or the symmetry~\cite{Davoudi:2020yln}.
Prepotential and loop-string-hadron formulations solve the non-Abelian Gauss's law locally in gauge-invariant variables~\cite{Mathur:2004kr,Anishetty:2009nh,Mathur:2015wba,Raychowdhury:2018osk,Raychowdhury:2019iki,Kadam:2022ipf,Kadam:2024ifg,Burbano:2024uvn}, the $q$-deformed formulation replaces the gauge group by a quantum group and keeps a deformed gauge symmetry exact~\cite{Zache:2023dko,Hayata:2023bgh}, and a large-$N_c$ truncation keeps only the electric states that contribute to a specified order in $1/N_c$, where $N_c$ is the number of colors~\cite{Ciavarella:2024fzw,Ciavarella:2024cyt,Ciavarella:2025bsg,Modi:2026syn}.
All of these are truncated by a cutoff on the size of the representation.
At weak coupling the wave function spreads over many irreps, so the cutoff needed at fixed precision grows as $g$ goes to zero.

Magnetic (group-element) bases instead diagonalize the link operators and the magnetic Hamiltonian~\cite{Bauer:2021gek,Jakobs:2023lpp,DAndrea:2023qnr,Romiti:2023hbd,Grabowska:2024emw}.
Several approaches of this type exist in the literature.
Restricting the continuous gauge group to a finite subgroup preserves group multiplication and exact gauge invariance~\cite{Lamm:2019bik,Alexandru:2019nsa,Ji:2020kjk,Alam:2021uuq,Alexandru:2021jpm,Ji:2022qvr,Gustafson:2022xdt,Gustafson:2023kvd,Gustafson:2024kym,Perez:2025cxl,Gustafson:2026bkx}, but the primitive finite subgroups of \suthree are finitely many, the largest being $S(1080)$~\cite{MillerBlichfeldtDickson1916,Flyvbjerg:1985ad}, so no sequence of them approaches the full group~\cite{Bhanot:1981xp,Alexandru:2019nsa,Hartung:2022hoz}.
For \uone, magnetic formulations that sample the continuous group directly have been developed~\cite{Drell:1978hr,Kaplan:2018vnj,Unmuth-Yockey:2018xak,Haase:2020kaj,Bender:2020ztu,Paulson:2020zjd,Bauer:2021gek,Grabowska:2022uos,Kane:2022ejm,Kane:2022rlr}.

Other approaches depart from the Kogut--Susskind link Hilbert space altogether.
Quantum link models represent the link by operators on a finite-dimensional space with exact gauge invariance, and reach the continuum by dimensional reduction~\cite{Chandrasekharan:1996ih,Brower:1997ha,Brower:2003vy}.
Light-front formulations drop the lattice regulator and truncate a discretized light-front Fock space~\cite{Kreshchuk:2020dla}.
The orbifold lattice uses non-compact complex link variables and is truncated like a scalar field~\cite{Buser:2020cvn,Bergner:2024qjl,Halimeh:2024bth,Bergner:2026duh}.
Field-amplitude formulations fix the gauge directly in terms of the gauge field, in axial gauge~\cite{Yao:2026rya} or maximal-tree gauge~\cite{Li:2026ppp}, and digitize the resulting non-compact field at each site.
For these formulations, bounds on the number of qubits
required at fixed energy and precision have been obtained
which remain finite as $g\to0$ in the pure gauge theory.
Their relation to the continuum limit of the compact
theory remains to be established.

Within the \suthree Kogut--Susskind formulation, to our knowledge no systematically improvable truncation has been shown to require a bounded number of basis states at fixed precision as the bare gauge coupling $g$ goes to zero.
In practice, as in Euclidean lattice methods, one never takes the lattice spacing to zero, but makes a sequence of measurements at ever smaller lattice spacings and extrapolates to the continuum limit~\cite{Hasenfratz:1981tw,Carena:2021ltu,Clemente:2022cka,Carena:2022hpz,Gross:2025qae,Kane:2025ybw,Siew:2026fax,Ciavarella:2026ovs}.
The actual minimum numerical value of the bare coupling needed to achieve physical results in QCD is an open question that depends on the observable of interest.
It is worth noting that the values of the bare coupling used in Euclidean lattice calculations may not be the same as those needed for Hamiltonian simulations. This is because the bare coupling required for a given physical accuracy depends on the full details of the regularization~\cite{Hasenfratz:1981tw,Carena:2021ltu,Tong:2021rfv,Clemente:2022cka,Carena:2022hpz,Gross:2025qae,Kane:2025ybw,Ciavarella:2026ovs}.

A weak-coupling truncation was proposed for \uone in \cite{Haase:2020kaj}, improved in \cite{Bauer:2021gek}, and extended to \sutwo via the mixed basis approach in \cite{DAndrea:2023qnr,Grabowska:2024emw,Froland:2025bqf}.
This work extends the mixed basis approach to \suthree.
In this basis, the eigenvalues of the magnetic loop operators are retained as continuous  coordinates, while the dependence on their eigenvectors is expanded in irreducible representations of \suthree acting by conjugation. 
We derive closed-form expressions for the matrix elements of the loop operators, left and right electric fields, and electric Casimir between general mixed basis states.
These expressions are applicable to arbitrary multi-plaquette systems.

For a single plaquette, Gauss's law eliminates the eigenvector dependence of the wave function entirely, allowing us to study the truncation of the eigenvalue degrees of freedom in isolation.
The one-plaquette truncation is based on a simple idea: sample the wave function only where it has appreciable support.
This is realized by an adaptive grid which scales to match the localization of the wave function.
Interestingly, when the grid is taken to its full extent, we recover exactly the irrep truncation (see~\cref{sec:solver}).
The result is a family of finite-dimensional Hamiltonians that provide systematically improvable approximations to the one-plaquette problem.

\Cref{fig:motivation} compares the one-plaquette spectra obtained with the mixed and electric (irrep) basis truncations at fixed Hilbert space dimension.
The two spectra agree at intermediate to strong couplings, but differ sharply at weak coupling, where the electric basis becomes inefficient~\cite{Ciavarella:2025tdl,Draper:2026kxu}.
At fixed precision the irrep cutoff $\Lambda$ must grow as $\Lambda\propto1/g$, so the singlet-sector dimension grows as $\sim\Lambda^2/2\propto g^{-2}$.
We find numerically that a fixed number of basis states suffices to maintain a fixed relative precision in the ground-state energy throughout the weak-coupling range studied.

On larger lattices, the relative orientations of the eigenvectors of different loops become physical degrees of freedom.
In a companion paper~\cite{DAndrea2026paper2}, we study the truncation of these additional degrees of freedom and the dependence of the required truncation on lattice size.

\section{Hamiltonian formulation and gauge fixing}
\label{sec:setup}

We work with a pure \suthree gauge theory on a \(d\)-dimensional hypercubic spatial lattice with lattice spacing \(a\), following closely the conventions of Ref.~\cite{DAndrea:2023qnr}.
For a detailed introduction to Hamiltonian lattice gauge theory, see also Refs.~\cite{Kogut:1979wt,Zohar:2014qma,Banuls:2019bmf,Zohar:2021nyc,Bauer:2022hpo}.

The Kogut–Susskind Hamiltonian~\cite{Kogut:1974ag} is
\begin{equation}\label{eq:KS}
 \hat H=\frac{g^2}{2a}\sum_\ell\hat E_\ell^2
 +\frac{1}{2g^2a}\sum_\Box\Tr\bigl(2I-\hat P_\Box-\hat P_\Box^\dagger\bigr)
 \,,
\end{equation}
where the sum over $\ell$ is a sum over all links of the spatial lattice, the sum over $\Box$ is a sum over plaquettes of the spatial lattice, $g$ is the bare coupling, and $\hat P_{\Box}$ is the
ordered product of the four link matrices $\hat U_{\ell}$ around a plaquette, with each unoriented plaquette counted once.

The Hilbert space of the gauge field at a single link $\ell$ of the lattice is $L^2(\suthree)$, the space of square-integrable functions over the gauge group with respect to the Haar measure. This space is acted on by a link operator $\hat U_{\ell}^{ij}$, $i,j=1,2,3$, and left and right electric operators $\hat E^{a}_{L,\ell}$, and $\hat E^a _{R,\ell}$, $a=1,\hdots,8$.
Withholding the link label $\ell$, their defining commutation relations are

\begin{equation}\label{eq:comm}
 \begin{aligned}
 [\EL^a,\hat U]&=T^a\hat U&\qquad [\ER^a,\hat U]&=\hat UT^a\\
 [\EL^a,\EL^b]&=-if^{abc}\EL^c& [\ER^a,\ER^b]&= if^{abc}\ER^c
 \,,
 \end{aligned}
\end{equation}
with $a=1,\ldots,8$ running over the Hermitian generators of \suthree, normalized such that $\tr(T^a T^b) = \tfrac{1}{2} \delta^{ab}$. It follows from these commutators that the left and right electric fields commute with each other, $[\EL^a, \ER^b] = 0$, as they must, since they generate commuting transformations
\begin{align}
    e^{i \EL^a \omega^a} \ket{U} = |V^{-1} U \rangle\,, \qquad e^{i \ER^a \omega^a} \ket{U} = | U V^{-1} \rangle
    \,,
\end{align}
for $U,V \in \suthree$ and where $e^{i \omega^a T^a} = V$.
The left electric field generates left group multiplication, while the right electric field generates right group multiplication.
It is useful to take their difference to define a generator of conjugation
\begin{equation}\label{eq:L}
 \hat L^a\equiv\ER^a-\EL^a
\end{equation}
which acts on states by $\ket{U} \xmapsto{\hat L} \ket{V U V^{-1}}$.
Kogut and Susskind call this operator the ``total color carried by a link''~\cite{Kogut:1974ag}. Physically, $\sum_{\ell} \hat{L}^a_{\ell}$ measures the global conserved charge\footnote{When fermions are present, the operator that measures the total charge must include an additional matter term.}.

Let integer vectors $n$ label the sites of the hypercubic lattice, $e_i$ label the unit directions of the lattice and the pair $\ell = (n,e_i)$ label a link of the lattice. The Kogut--Susskind Hamiltonian \cref{eq:KS} is gauge invariant under the transformation
\begin{align}\label{eq:KS-gauge-transformation}
    \EL(n, e_i) &\longrightarrow \Omega(n) \EL(n, e_i) \Omega(n)^\dagger \\ \nn
    \ER(n, e_i) &\longrightarrow \Omega(n+e_i) \ER(n, e_i) \Omega(n+e_i)^\dagger \\ \nn
     \hat U(n, e_i)  &\longrightarrow \Omega(n) \hat U(n, e_i) \Omega(n + e_i)^\dagger, \qquad \Omega(n) \in \suthree
\end{align}
at each lattice site.
In \cref{eq:KS-gauge-transformation} and elsewhere, the omission of a Lie algebra index denotes $\EL=\EL^a T^a$, $\ER=\ER^a T^a$, and $\hat L=\hat L^a T^a$, with $a$ summed.

To see why gauge fixing is useful for our purposes, consider the problem of sampling the wave function in a magnetic basis at weak coupling.
As $g$ tends to zero, the magnetic term in~\cref{eq:KS} energetically favors configurations for which each plaquette product $\hat P_\Box$ is close to the identity.
However, by~\cref{eq:KS-gauge-transformation}, a gauge transformation at either end of a link can set the value of the link to any element of \suthree while leaving the physical wave function unchanged.
The localization of the wave function at weak coupling is therefore encoded in correlations between the link variables.
In fact, the marginal probability distribution of any individual link variable is uniform with respect to the Haar measure, independently of the coupling.
By fixing the gauge, we can work directly in variables in which the wave function localizes.
For instance, on a lattice consisting of a single plaquette, the only remaining degree of freedom is the plaquette itself.

For concreteness, we will assume that the gauge fixing proceeds by a maximal tree construction~\cite{Creutz:1976ch}.
We work through the example of two open plaquettes in~\cref{app:tree}.
The maximal-tree construction can also be extended to include fermions in the fundamental representation~\cite{BronzanVaughan1993,Grabowska2026chiral}.

As a result of this gauge fixing, the degrees of freedom of the theory are reduced from the link operators $\hat U_{\ell}$ to a collection of loop operators $\hat{X}_{\kappa}$.
The number of loop operators and their interactions depend on the spatial dimension, the boundary conditions, and the choice of maximal tree; see, e.g.,~\cite{Muller:1983rs,Bronzan:1984xb,Ligterink:2000ug,Mathur:2015wba,Grabowska:2022uos,Kane:2022ejm,Kane:2022rlr,Grabowska:2024emw,Burbano:2024uvn}.
Generally, on a lattice with $N_s$ lattice sites and $N_\ell$ links, the number of independent loop variables is $N = N_\ell - N_s + 1$.
In the gauge-fixed theory, all gauge redundancy is removed except for a single global transformation~\cite{Grabowska:2024emw,Burbano:2024uvn}
\begin{equation}\label{eq:conj}
 (X_1,\ldots,X_N)\longmapsto( h X_1 h^{-1},\ldots, h X_N h^{-1}),
\end{equation}
for $h \in \suthree$.
This transformation is generated by the total charge operator $\hat L_{\text{tot}} = \sum_{\kappa=1}^{N} \hat L_{\kappa}$.
In the absence of charged matter, the only physical sector is $\hat L_{\text{tot}}=0$. Then in the gauge-fixed theory, local Gauss's law is enforced automatically, and the constraint on physical states becomes
\begin{align}
    \hat L_{\text{tot}} \ket{ \Psi_{\text{physical}}} = 0.
\end{align}
In view of~\cref{eq:conj}, this constraint acts on the loop variables by conjugation \(X\mapsto hXh^{-1}\), rotating their eigenvectors while leaving their eigenvalues unchanged.

A finite set of points sampled from the gauge group cannot be closed under left and right multiplication by arbitrary group elements, making it difficult to implement the gauge transformations of~\cref{eq:KS-gauge-transformation} on the truncated Hilbert space.
By performing the gauge fixing before truncation, we need only accommodate the global transformation~\cref{eq:conj}.
We are therefore free to sample the eigenvalues of the loop operators independently of the imposition of Gauss's law.
This provides a second motivation, independent of the localization of the wave function at weak coupling, for treating the eigenvalues and eigenvectors of the loop operators separately.

\section{Eigenvalue-eigenframe coordinates}
\label{sec:geometry}

Every $U\in\suthree$ can be decomposed as
\begin{equation}\label{eq:VDV}
 U=V\,D(\phi)\,V^\dagger\,,\qquad
 D=\mathrm{diag}\bigl(e^{i\phi_1},e^{i\phi_2},e^{i\phi_3}\bigr)
 \,,
\end{equation}
where the phases satisfy $\phi_1+\phi_2+\phi_3=0$ and $V\in\suthree$.
The diagonal entries of $D$ are the eigenvalues of $U$, while the columns of $V$ are its eigenvectors.
We refer to the phases $\phi_k$ as \textit{eigenphase coordinates}.
Since $U$ has unit determinant, only two of the three eigenphases are independent.
The remaining $8-2=6$ coordinates specify the directions of the three eigenvectors, up to an arbitrary choice of phase for each.
We refer to any such choice of coordinates as \textit{eigenframe coordinates}.

The Kogut--Susskind Hamiltonian treats these two sets of coordinates quite differently~\cite{Ligterink:2000ug,DAndrea:2023qnr}.
In particular, the coupling controls the eigenphase dependence of the ground-state wave function, which becomes sharply localized at weak coupling.
The eigenframe dependence is governed instead by Gauss's law and by the interactions among loops.
This suggests that the two kinds of coordinates may require very different resolutions when sampling the wave function for quantum or classical simulation.

The simplest setting in which to see this is the one-plaquette theory, consisting of four sites joined by four links.
After gauge fixing, the dynamical degree of freedom is the single loop operator $\hat X = \hat P_{\Box}$, the plaquette itself.
We denote its value in the magnetic basis by $U\in\suthree$.
The magnetic term is a trace, and so it is invariant under conjugation $U \mapsto h U h^{-1}$.
It depends only on the eigenvalues $e^{i\phi_k}$ of $U$,
\begin{equation}\label{eq:magnetic-class}
 \Tr\bigl(2I-U-U^\dagger\bigr)=2\sum_{k=1}^3\bigl(1-\cos\phi_k\bigr)
 \,,
\end{equation}
and does not depend on the eigenframe.
At any $U$ with distinct eigenvalues, the six directions that rotate the eigenframe while holding the eigenvalues fixed cost no magnetic energy.
The physical states share this property.
The residual Gauss's law requires one-plaquette states to be invariant under $\ket{U} \xmapsto{\hat L} \ket{h U h^{-1}}$, so physical wave functions are functions of the eigenvalues alone.

\begin{figure}[!htb]
\centering
\includegraphics[width=\columnwidth]{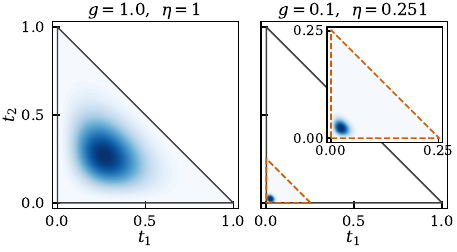}
\caption{
The reduced ground-state density $|\tilde\Phi_0|^2$ of the one-plaquette problem plotted on the Weyl alcove in $t$ coordinates~\cref{eq:t-coords}.
Left: At $g=1$, the ground state fills the whole alcove.
Right: At $g=0.1$, the wave function shrinks to a small region near the origin.
The color scales are normalized separately.
The dashed triangle in the right plot shows the size of the adaptive window $\eta=0.251$ at this coupling.
Both solutions use a grid parameter $M=28$ and window constant $c=0.475\sqrt{M}$.
}
\label{fig:density}
\end{figure}

The coupling controls only the eigenvalue dependence.
Near the identity we can write $U=e^{iA}$, where $A=A^aT^a$ is a traceless Hermitian matrix, and expand
\begin{align}\label{eq:localization}
 \Tr\bigl(2I-U-U^\dagger\bigr)&=\Tr A^2+O(A^4)\nonumber\\
 &=\tfrac12A^aA^a+O(A^4)
 \,.
\end{align}
After gauge fixing, Gauss's law fixes the electric fields on the three tree links in terms of the field of the loop, so each of the four links contributes $\hat E^2$ to the electric term of~\cref{eq:KS}.
To leading order in $A$, the Hamiltonian is then
\begin{align}\label{eq:H1-quadratic}
 \hat H\simeq-\frac{2g^2}{a}\frac{\partial^2}{\partial A^a\partial A^a}+\frac{1}{4g^2a}A^aA^a
 \,.
\end{align}
The electric term scales as $g^2$ and the magnetic term as $1/g^2$, so the ground state is approximately Gaussian in $A$ with width $O(g)$.
As $g$ tends to zero, the wave function concentrates in an $O(g)$ neighborhood of the identity.
We solve this limit in~\cref{sec:harmonic}.
The effect is shown in \cref{fig:density}: at $g=1$ the ground-state density fills the whole eigenvalue domain, while at $g=0.1$ it occupies a small corner near the identity.
The eigenframe dependence, by contrast, is constant at every coupling.

This suggests truncating the two kinds of coordinates separately.
One might wish to resolve the eigenvalues finely, in a region that shrinks with $g$, and organize the eigenframe dependence by how it transforms under conjugation, keeping only as much as the physics requires.
This is fundamentally the approach taken in this work. It is important to note, however, that on larger lattices the separation is less clean.
There, plaquettes interact with each other, and physical states gain eigenframe dependence.
That dependence is the subject of \cref{sec:basis} and of the companion paper~\cite{DAndrea2026paper2}.

\begin{figure}[h]
    \centering
    \includegraphics[width=\columnwidth]{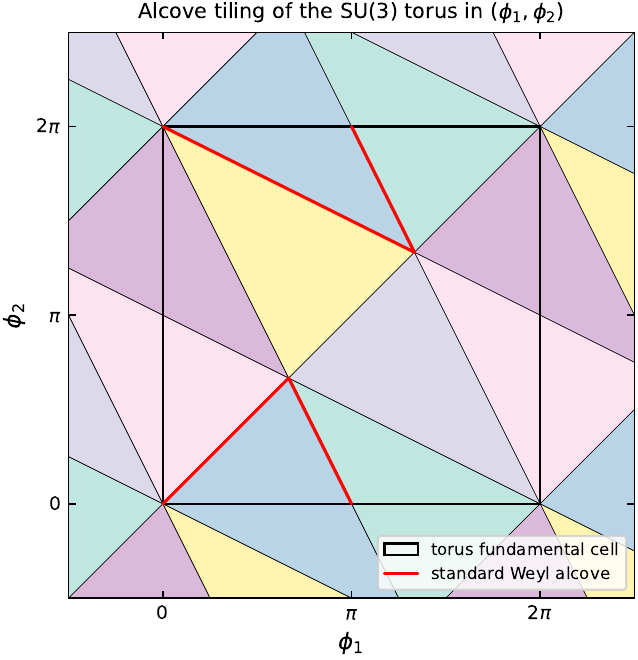}
    \caption[Maximal torus and Weyl alcove]{The maximal torus (black square) and standard Weyl alcove (red triangle) are embedded in the eigenvalue space ($\phi_1, \phi_2$). Because of the periodicity of the torus, the outlined red region is a single continuous triangular region.}
    \label{fig:alcove_tiling}
\end{figure}
\begin{figure}[!t]
\centering
\begin{tikzpicture}[x=1.2cm,y=1.2cm,font=\small]
 \coordinate (I) at (0,0);
 \coordinate (Z2) at (3.2,0);
 \coordinate (Z1) at (1.6,2.771);
 \fill[blue!6] (I)--(Z2)--(Z1)--cycle;
 \draw[thick] (I)--(Z2)--(Z1)--cycle;
 \node[below left=-1pt] at (I) {$I$};
 \node[below right=-1pt] at (Z2) {$\zeta^2 I$};
 \node[above=-1pt] at (Z1) {$\zeta I$};
 \node[below=2pt,font=\footnotesize] at (1.6,0) {$e^{i\phi_2}=e^{i\phi_3}$};
 \node[rotate=60,font=\footnotesize,anchor=south] at (0.68,1.38) {$e^{i\phi_1}=e^{i\phi_2}$};
 \node[rotate=-60,font=\footnotesize,anchor=south] at (2.52,1.38) {$e^{i\phi_1}=e^{i\phi_3}$};
 \node[font=\footnotesize] at (1.6,-0.65) {Weyl alcove $\phi\in\alc$};
\end{tikzpicture}
\caption{The Weyl alcove in eigenphase coordinates. Its vertices correspond
to the three center elements of \suthree. Two eigenvalues coincide on each
edge, as indicated by the wall labels; in the interior all three are distinct.}
\label{fig:alcove}
\end{figure}
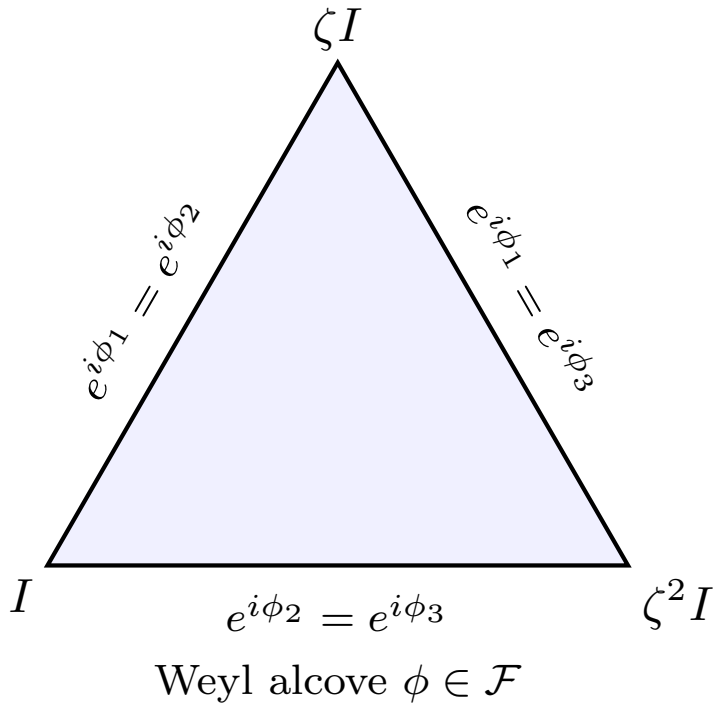

To make use of the above observation, we need to develop some language for the eigenvalue-eigenframe coordinate split, the subject to which we now turn.
Let $U=VDV^\dagger$, the decomposition given in~\cref{eq:VDV}.
As a manifold, the eigenvalue space in which $D$ lives is the two dimensional torus $T^2 = \{ (e^{i\phi_1}, \, e^{i \phi_2}) \,\, | \,\, \phi_1,\phi_2 \in [0,2\pi)  \}$, referred to in this context as the maximal torus.
The third eigenvalue is constrained by $U$ having determinant one.
The maximal torus is further reduced by a redundancy in \cref{eq:VDV}, since the eigenvalues of a matrix carry no intrinsic ordering.
Simultaneously permuting the phases $\phi_k$ and the columns of $V$ produces the same matrix $U$.
In the $(\phi_1,\phi_2)$ plane, the permutations of the phases are generated by the reflections over the lines $\phi_i = \phi_j$ for distinct $i,j = 1,2,3$.
This fundamental reflection symmetry is referred to as the \textit{Weyl group}.
The Weyl group of \suthree is isomorphic to $S_3$, the permutations on three elements.
Including periodicity, the lines of reflection tile the maximal torus into six congruent triangles; see \cref{fig:alcove_tiling}.
By choosing one triangular region as a representative, we alleviate the redundancy and implicitly pick an order for the eigenvalues.
We take
\begin{equation}\label{eq:alcove}
 \alc:\qquad \phi_3\le\phi_2\le\phi_1\le\phi_3+2\pi
 \,,
\end{equation}
referred to in the literature as the Weyl alcove~\cite{Baaquie:1988xk}.
In the $(\phi_1, \phi_2)$ plane, the alcove is a triangle whose three vertices correspond to the center elements $I$, $\zeta I$ and $\zeta^2I$ of \suthree, with $\zeta=e^{2\pi i/3}$.
On each edge of the alcove two eigenvalues coincide, and at its vertices all three eigenvalues are degenerate.
\Cref{fig:alcove} displays the alcove.

The coordinate split in \cref{eq:VDV} carries a second redundancy: multiplying any column of $V$ by an overall phase leaves $U$ unchanged.
Since $V$ has unit determinant, the three phases must multiply to one, so only two of these phase rotations are independent, and the set of redundancies again forms the diagonal subgroup $T^2$.
We refer to these transformations as rephasing the eigenvectors.
The space of eigenframes is therefore the six-dimensional
coset space $\suthree/T^2$, known as the \textit{flag
manifold} (Sec.~23.3 of Ref.~\cite{FultonHarris1991}; see also Ref.~\cite{Brion2005}).
A flag is a nested chain of subspaces, here a line inside a plane inside $\mathbb{C}^3$.
The first eigenvector spans the line and the first two span the plane, so each eigenframe, up to rephasing, is one flag, and the flag manifold is the space of all flags.
The analogous space for \sutwo is the two-sphere
$\sutwo/\uone\simeq S^2$, whose points specify the
axis of rotation in the axis-angle parametrization.

For distinct eigenvalues, a point in the interior of the Weyl alcove $\alc$ together with a point in the flag manifold $G/T^2$ uniquely specifies a group element.
On the walls of the alcove, two or more eigenvalues coincide, and rotations within the corresponding degenerate eigenspace leave the group element unchanged.
The eigenframe coordinates are therefore singular at the walls, much as the azimuthal angle is singular at the poles of a sphere.
Although the walls have Haar measure zero, the
coordinate singularities give rise to divergent
coefficients in the expressions for the electric
operators, as we will see in~\cref{sec:electric,sec:casimir}.

The Haar measure of the group factorizes over the two coordinates. If
$\dd\mu_{G/T}$ is the invariant measure on the coset manifold, normalized to
one, then the Haar measure over \suthree is, in $VDV^\dagger$ coordinates,
\begin{equation}\label{eq:haar}
\dd\mu_G(U)=\Delta(\phi)^2\,\dd\phi_1\,\dd\phi_2\;\dd\mu_{G/T}(V)\,,\qquad
 \phi\in\alc
 \,,
\end{equation}
where $\Delta(\phi)$ is the \textit{Weyl denominator} (Ch.~17 of Ref.~\cite{Bump2013}; Sec.~26.2 of Ref.~\cite{FultonHarris1991}),
\begin{equation}\label{eq:Delta}
\Delta(\phi)=8\prod_{i<j}\sin\frac{\phi_i-\phi_j}{2}
 \,,
\end{equation}
an antisymmetric trigonometric function of the eigenphases.
The factorization~\cref{eq:haar} fixes
the overall normalization of $\dd\mu_G$ so that the eigenphase factor is plain
$\dd\phi_1\dd\phi_2$; the group measure is then not normalized to one, which
has no physical consequence.

\section{The mixed basis}
\label{sec:basis}

We now develop the mixed basis.
Recall that the generator of conjugation $\hat L^a=\ER^a-\EL^a$ acts solely on the eigenframe coordinate $V$, leaving the eigenphases $\phi$ unchanged.
It is natural to expand the eigenframe dependence of a wave function in irreducible representations of the conjugation group, while retaining the eigenphases as continuous coordinates.
The resulting basis is mixed in the sense that the eigenphases are magnetic-type variables, while the quantum numbers associated with conjugation are electric-type variables. 
The change of basis itself is unitary and involves no truncation of the Hilbert space.
Its utility lies in the freedom to truncate the eigenphase and eigenframe degrees of freedom independently.

In this section we construct the mixed basis for a general \suthree loop variable.
In~\cref{sec:oneplaq} we specialize to the one-plaquette problem, where only the singlet channel is physical, and develop a truncation of the eigenphase degrees of freedom.
We return to the general case in~\cref{sec:ops}, where we derive the matrix elements of the loop and electric-field operators.

\subsection{Flag-manifold harmonics}
\label{sec:harmonics}

We treat the eigenframe dependence of a state in the same way as in the \sutwo mixed basis~\cite{DAndrea:2023qnr}, so we begin by recalling how it entered there.
In that work, a group element was written in axis-angle coordinates, $U=e^{-i\omega\,\hat n\cdot\bm\sigma/2}$.
The rotation axis $\hat n$ plays the role of the eigenframe $V$.
The dependence on $\hat n$ was captured by an expansion in spherical harmonics $Y^\ell_m(\hat n)$.
These are the eigenfunctions of $\hat L^2$ and $\hat L^z$, with $\hat L^a$ as in~\cref{eq:L}.
 
To generalize to \suthree, it is useful to note that the ordinary spherical harmonics are a special case of the Wigner $D$-matrices~\cite{Varshalovich:1988ifq}.
In particular,
\begin{equation}\label{eq:Y-su2}
 Y^\ell_m(\hat n)=\sqrt{\frac{2\ell+1}{4\pi}}\;D^{\ell\,*}_{m0}(\alpha,\beta,\gamma) 
 \,,
\end{equation}
where $(\alpha,\beta,\gamma)$ are the Euler angles of a rotation carrying $\hat z$ to $\hat n$.
That is, the spherical harmonics are (conjugated) integer-$\ell$ Wigner $D$-matrices with their right index set to zero, up to normalization.
The right index being zero is what makes them functions of the axis $\hat n$ alone.
Rotating the frame about $\hat n$ shifts $\gamma\mapsto\gamma+\gamma'$, under which $D^\ell_{mm'}$ picks up a phase $e^{-im'\gamma'}$.
This phase is trivial only for $m'=0$.
Only representations carrying integer $\ell$ have an $m'=0$ state; the half-integer representations do not appear in~\cref{eq:Y-su2}.
 
The same construction can be carried out for \suthree.
We write an irreducible representation of \suthree as $R=(r,s)$, with dimension $d_R=\tfrac12(r+1)(s+1)(r+s+2)$ and quadratic Casimir $\Cas(R)=\tfrac13(r^2+rs+s^2)+r+s$, so that $(1,0)$, $(0,1)$ and $(1,1)$ are the triplet, antitriplet and octet.
The more common label $(p,q)$ is reserved in this work for the electric irreps of~\cref{sec:oneplaq} and for weights, so we use $(r,s)$ for the representation of conjugation, generated by $\hat L^a$.
Within $R$ we use the isospin and hypercharge labels $\alpha=(I,I_3,Y)$ of the chain $\suthree\supset\sutwo\times\mathrm{U}(1)$, in the phase convention of de Swart~\cite{deSwart:1963pdg,Hecht:1965foo}.
Recall that, in hypercharge-isospin labeling, a state $\ket{R;\,(I,I_3,Y)}$ within the $R$ irrep has weight $(I_3,Y)$.
Representation matrices are written $D^R_{\alpha\beta}(V)$, and are taken to be unitary.

For \suthree, the freedom to rotate the frame about $\hat n$ is replaced by the freedom to rephase the columns of $V$, as in \cref{sec:geometry}.
Under $V\mapsto Vt$, with $t\in T^2$, the matrix element $D^R_{\alpha\beta}(V)$ picks up the phase $D^R_{\beta\beta}(t)$.
This phase is unity for all $t$ precisely when $\beta$ has \emph{zero weight}, $(I_3,Y)=(0,0)$.

An \sutwo irrep contains at most one state with $m=0$.
In \suthree even the octet has two zero-weight states, the $\eta$ and the $\pi^0$ of the eightfold way.
We distinguish them by their isospin $I_0$, which is $0$ for the $\eta$ and $1$ for the $\pi^0$.

An irrep $(r,s)$ contains a zero weight if and only if it has zero \emph{triality}, $r-s\equiv0\bmod 3$.
This is the \suthree analog of the restriction to integer $\ell$ in \cref{eq:Y-su2}.
For these irreps the $\suthree\supset\sutwo\times\mathrm{U}(1)$ branching rule, Eq.~(1b) of Ref.~\cite{Hecht:1965foo}, gives the allowed isospins at zero weight,
\begin{equation}\label{eq:I0-set}
 I_0=\frac{|r-s|}{3}+j\,,\qquad j=0,\ldots,\min(r,s)\,.
\end{equation}
Each of the $\min(r,s)+1$ values of $I_0$ labels one zero-weight state.
In group-theoretic terms, $I_0$ resolves the inner multiplicity of the zero weight in $(r,s)$.
For example, the decuplet $(3,0)$ has just one such state, with $I_0=1$.

We then take the \emph{flag-manifold harmonics} to be
\begin{equation}\label{eq:Y}
 \Y^R_{\alpha;I_0}(V)=\sqrt{d_R}\;D^R_{\alpha,(I_0,0,0)}(V)
 \,,
\end{equation}
for triality-zero $R$.
By construction, these functions are invariant under
right multiplication by elements of $T^2$,
\begin{align}
    \Y^{R}_{\alpha;I_0}(Vt)
    = \Y^{R}_{\alpha;I_0}(V), \qquad t \in T^2
    \,,
\end{align}
and are therefore functions on the flag manifold $\GT$.
Both the spherical harmonics and the flag-manifold
harmonics owe their name to the fact that they are
eigenfunctions of the Laplacian on their respective
spaces.
For the flag manifold,
\begin{align}
    \hat L^2\, \Y^{R}_{\alpha;I_0}
    = \Cas(R)\, \Y^{R}_{\alpha;I_0} \,.
\end{align}

Under a gauge transformation $V\mapsto hV$, the
harmonics transform as
\begin{align}\label{eq:Y-transform}
    \Y^{R}_{\alpha;I_0}(hV)
    = D^{R}_{\alpha\beta}(h)\,\Y^{R}_{\beta;I_0}(V)
    \,,
    \qquad h\in\suthree
    \,.
\end{align}
They inherit the orthonormality of the representation
matrix elements,
\begin{align}\label{eq:Y-ortho}
    &\int_{\GT} \dd\mu_{G/T}(V)\;
    \Y^{R'*}_{\alpha';I_0'}(V)\,
    \Y^{R}_{\alpha;I_0}(V)
    \nonumber\\
    &\qquad\qquad =
    \delta_{R'R}\,\delta_{\alpha'\alpha}\,
    \delta_{I_0'I_0} \,,
\end{align}
and form a complete basis for functions on $\GT$.

\subsection{States in the mixed basis}

We can now switch from the magnetic basis to the mixed
basis by replacing the six continuous eigenframe coordinates
with the six discrete quantum numbers labeling the
flag-manifold harmonics.
Concretely, a mixed basis ket is defined by its overlap with a group-element ket,
\begin{align}\label{eq:mixed-overlap}
    \braket{U'}{\phi;\,R;\,\alpha;\,I_0} = \frac{\delta^2(\phi'-\phi)}{\Delta(\phi)}\, \Y^{R}_{\alpha;I_0}(V') \,,
\end{align}
where $U'=V'D(\phi')V'^\dagger$ as in \cref{eq:VDV}.
Each mixed basis state is labeled by two continuous eigenphases $\phi=(\phi_1,\phi_2)$, two irrep labels $R=(r,s)$, three within-irrep labels $\alpha=(I,I_3,Y)$, and one inner-multiplicity label $I_0$.

In this basis a general one-loop wave function takes the form
\begin{equation}\label{eq:expansion}
 \psi(\phi,V)=\frac{1}{\Delta(\phi)}\sum_{R,\alpha,I_0}
 \Y^R_{\alpha;I_0}(V)\,\tilde\Phi^R_{\alpha;I_0}(\phi)
 \,,
\end{equation}
where $R$ runs over all triality-zero irreps.
We refer to $\tilde\Phi^R_{\alpha;I_0}(\phi)$ as the \textit{reduced wave function} in channel $(R, \alpha; I_0)$.
The two factors of $1/\Delta$ in the norm cancel the Jacobian in \cref{eq:haar}.
Using \cref{eq:Y-ortho} the norm is an integral over the Weyl alcove
\begin{equation}\label{eq:norm}
 \langle\psi,\psi\rangle=\sum_{R,\alpha,I_0}\int_\alc\dd\phi_1\dd\phi_2\;
 \bigl|\tilde\Phi^R_{\alpha;I_0}(\phi)\bigr|^2 
 \,.
\end{equation}

The above describes a change of basis on a single loop variable.
For a lattice with $N$ independent loops we make such a change of basis on each loop separately.
The resulting basis states are tensor products
\begin{align}
    \ket{\phi; R; \alpha; I_0}_1 \, \otimes \, \cdots \, \otimes \, \ket{\phi; R; \alpha; I_0}_N
    \,.
\end{align}
The residual gauge transformation in \cref{eq:conj} acts on all $N$ eigenframes at once.
Physical states therefore belong to the
singlet subspace of $R_1\otimes\cdots\otimes R_N$.
For a single loop this requires $R_1=(0,0)$ and the wave function is independent of the eigenframe.
With two loops, for example, two octets can couple to a singlet, and the wave function can depend on the relative orientation of the eigenframes.
We derive the operator matrix elements for general $R$ in \cref{sec:ops} and treat the truncation of the nonsinglet channels in the companion paper~\cite{DAndrea2026paper2}.

\subsection{Weyl symmetry of the reduced wave functions}
\label{sec:channel-law}

Recall from~\cref{sec:geometry} that the decomposition $U=VD(\phi)V^\dagger$ has two redundancies.
The first is the rephasing redundancy of~\cref{sec:geometry}: each column of $V$ is defined only up to a phase, subject to unit determinant. The second is that the columns and their corresponding eigenvalues can be permuted. 
The freedom to rephase the eigenvectors is already accounted for by the right-$T^2$ invariance of the flag-manifold harmonics.
It is useful to ask what the freedom to
reorder them implies for the reduced wave functions.

For a permutation $w\in S_3$, let $P_w$ be the corresponding permutation matrix and $n_w=(\det P_w)P_w$, where the sign ensures that $n_w\in\suthree$.
Since $D(w\phi)=n_wD(\phi)n_w^\dagger$, we have
\begin{align}
    U &= VD(\phi)V^\dagger \nn\\
      &= (Vn_w^\dagger)D(w\phi)(Vn_w^\dagger)^\dagger
      \,.
\end{align}
The wave function must therefore satisfy
\begin{equation}\label{eq:frame-permutation}
    \psi(\phi,V)=\psi(w\phi,Vn_w^\dagger)
    \,.
\end{equation}

A gauge transformation acts on the eigenframe by left multiplication, $V\mapsto hV$, and hence on the left index $\alpha$ of the harmonics by~\cref{eq:Y-transform}.
A permutation acts by right multiplication, $V\mapsto Vn_w^\dagger$, and hence on the right index $I_0$.
To see this explicitly, note that $D^R(n_w)$ permutes the weight spaces of $R$ and therefore preserves the zero-weight subspace.
We denote its restriction to this subspace by $\varrho_R(w)$, a representation of the Weyl group.

At fixed $R$ and $\alpha$, we collect the harmonics into a row $\Y^R_\alpha$ and the reduced wave functions into a column $\tilde\Phi^R_\alpha$, both indexed by $I_0$.
The multiplication law for representation matrices applied to~\cref{eq:Y} gives
\begin{equation}\label{eq:Y-permutation}
    \Y^R_\alpha(Vn_w^\dagger)
    =\Y^R_\alpha(V)\varrho_R(w)^\dagger
    \,.
\end{equation}
The Weyl denominator also changes under the permutation, $\Delta(w\phi)=(\det w)\Delta(\phi)$.
For the expansion~\cref{eq:expansion} to satisfy~\cref{eq:frame-permutation}, we must therefore have
\begin{equation}\label{eq:channel-law}
    \tilde\Phi^R_\alpha(w\phi)
    =(\det w)\,\varrho_R(w)\,\tilde\Phi^R_\alpha(\phi)
    \,.
\end{equation}
This determines how to extend the reduced wave functions from the Weyl alcove to the full torus.

For example, the two zero-weight states of the octet with $I_0=0,1$ correspond to the diagonal generators $T^8$ and $T^3$, respectively (Table~1 of Ref.~\cite{Hecht:1965foo}).
Interchanging the first two eigenvalues leaves $T^8$ unchanged and sends $T^3$ to $-T^3$.
By~\cref{eq:channel-law}, the reduced wave function with $I_0=0$ is therefore odd under this interchange, while that with $I_0=1$ is even.
Interchanging the second and third eigenvalues mixes the two functions.

For the singlet, $\varrho_{(0,0)}(w)=1$ for every permutation.
In this case the reduced wave function is simply antisymmetric under interchange of any two eigenvalues,
\begin{equation}\label{eq:singlet-permutation}
    \tilde\Phi(w\phi)=(\det w)\tilde\Phi(\phi)
    \,.
\end{equation}
We exploit this property in~\cref{sec:oneplaq} to construct a spectral expansion of the one-plaquette wave function.

\section{One plaquette}
\label{sec:oneplaq}

For a single plaquette, Gauss's law removes the eigenframe dependence of the wave function entirely, so the truncation of the eigenphases can be studied on its own.
We construct a family of truncated Hamiltonians by sampling the wave function on a grid whose extent follows the coupling, and study how many sampling points are needed for a given precision.

We consider a single plaquette
with open boundary conditions, consisting of four sites
joined by four links.
Maximal-tree gauge fixing uses the gauge freedom at three of the four sites to set all but one link operator to the identity, leaving $\hat X = \hat P_\Box$, the plaquette operator itself.
The gauge-fixed Hamiltonian then acts on a one-link Hilbert space, $L^2(\suthree)$, with Hamiltonian
\begin{equation}\label{eq:H1}
 \hat H=\frac{2g^2}{a}\hat E^2+\frac{1}{g^2a}\Bigl(3-\sum_{k=1}^3\cos\phi_k\Bigr)
 \,.
\end{equation}
The factor of four in the electric coefficient relative to~\cref{eq:KS} was explained in~\cref{sec:geometry}.

In the absence of charged matter the single loop must be in the singlet channel.
The only harmonic in \cref{eq:expansion} is then $\Y^{(0,0)}_{(0,0,0);0}=1$, so $\tilde\Phi(\phi)=\Delta(\phi)\psi(\phi)$.
Ligterink, Walet and Bishop~\cite{Ligterink:2000ug} reduce the eigenvalue problem for \cref{eq:H1} to
\begin{equation}\label{eq:radial}
 \begin{aligned}
 \frac1a\Bigl[&\frac{2g^2}{3}\bigl(-\partial_1^2-\partial_2^2+\partial_1\partial_2-3\bigr)\\
 &+\frac{1}{g^2}\Bigl(3-\sum_k\cos\phi_k\Bigr)\Bigr]\tilde\Phi
 =E\,\tilde\Phi\,,
 \end{aligned}
\end{equation}
where $\partial_i=\partial/\partial\phi_i$.
The left panel of \cref{fig:motivation} shows the spectrum obtained by exact diagonalization in a truncated electric basis.

For the singlet, the reduced wave function is antisymmetric under interchange of any two eigenvalues, as in~\cref{eq:singlet-permutation}.
On each wall of the alcove two eigenvalues coincide, so exchanging them leaves the point on the torus unchanged.
This holds also on the wall $\phi_1=\phi_3+2\pi$, where the two phases agree modulo $2\pi$.
Since the exchange reverses the sign of $\tilde\Phi$, the reduced wave function vanishes on all three walls.
We therefore solve \cref{eq:radial} on the triangular region $\alc$ with Dirichlet boundary conditions.

\subsection{S-functions and the discrete transform}

To solve~\cref{eq:radial} numerically, we employ a spectral method, in which the unknown wave function is expanded in a finite set of known functions.
The familiar Fourier series is an example of such an expansion.
A particularly attractive feature of Fourier series is that the expansion coefficients of a periodic, analytic function fall off exponentially with frequency (Sec.~2.10 of Ref.~\cite{Boyd2001}).
Consequently, a relatively small number of modes can suffice to approximate the function to high precision.

In our case, the reduced wave function $\tilde\Phi$ is periodic on the maximal torus and antisymmetric under the Weyl group.
It is therefore natural to seek a Fourier expansion in which each basis function individually possesses these symmetries.
Such an expansion is provided by the antisymmetric Weyl orbit functions, or $S$-functions~\cite{KlimykPatera2007}.

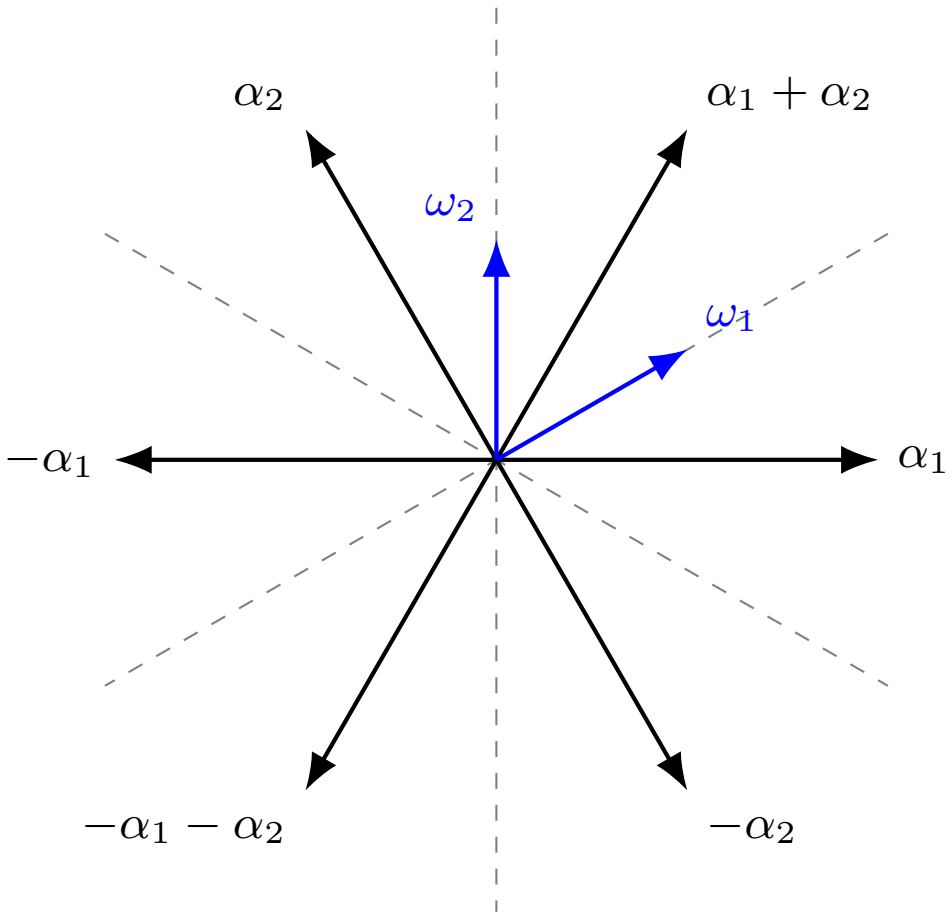
\begin{figure}[t]
    \centering
    \begin{tikzpicture}[
        scale=1.15,
        root/.style={-{Latex[length=2.5mm]}, thick},
        weight/.style={-{Latex[length=2.5mm]}, thick, blue},
        wall/.style={dashed, gray}
    ]
        \pgfmathsetmacro{\L}{2.2}
        \pgfmathsetmacro{\Lw}{\L/sqrt(3)}
        \foreach \ang in {30,90,150} {
            \draw[wall] (\ang:2.6) -- (\ang+180:2.6);
        }
        \draw[root] (0,0) -- (0:\L)   node[anchor=west]       {$\alpha_1$};
        \draw[root] (0,0) -- (60:\L)  node[anchor=south west] {$\alpha_1+\alpha_2$};
        \draw[root] (0,0) -- (120:\L) node[anchor=south east] {$\alpha_2$};
        \draw[root] (0,0) -- (180:\L) node[anchor=east]       {$-\alpha_1$};
        \draw[root] (0,0) -- (240:\L) node[anchor=north east] {$-\alpha_1-\alpha_2$};
        \draw[root] (0,0) -- (300:\L) node[anchor=north west] {$-\alpha_2$};
        \draw[weight] (0,0) -- (30:\Lw) node[anchor=south west] {$\omega_1$};
        \draw[weight] (0,0) -- (90:\Lw) node[anchor=south east] {$\omega_2$};
    \end{tikzpicture}
    \caption[The $A_2$ root system of \suthree]{The root system $A_2$ of \suthree. The six roots $\pm\alpha_1, \pm\alpha_2, \pm(\alpha_1+\alpha_2)$ (black) are related by the Weyl group $S_3$, whose reflection hyperplanes are shown dashed. The fundamental weights $\omega_1, \omega_2$ (blue) bound the dominant Weyl chamber.}
    \label{fig:a2-roots}
\end{figure}
Just as
the Fourier modes on a circle are labeled by integers,
the Fourier modes on the maximal torus of \suthree are
labeled by elements of a two-dimensional lattice, known
as the weight lattice.
The weight lattice is exactly the set of the allowed weights of all representations of \suthree, indexed by $(I_3,Y)$.
Let $\omega_1,\omega_2$ be fundamental weights, i.e. basis vectors for the weight lattice, so that any weight may be written as an integer linear combination of them.
Let $\lambda=(a,b)$ denote the weight $\lambda=a\omega_1+b\omega_2$.
Being an equilateral triangular lattice, two elements expressed in this basis have non-diagonal inner product
\begin{align}
    \langle \lambda, t \rangle = \lambda_i G_{ij} t_{j}\,, \qquad G = \frac{1}{3}\begin{pmatrix}
        2 & 1 \\ 1 & 2
    \end{pmatrix}
    \,.
\end{align}
The Weyl group $S_3$ contains three reflections of the weight lattice, one about each of the dashed lines in \cref{fig:a2-roots}. It is generated by the two reflections about the lines spanned by $\omega_1$ and $\omega_2$.
For $w\in S_3$, we denote its action on a weight $\lambda$ by $\lambda\mapsto w\lambda$.

To simplify the construction of the sampling grid, we introduce coordinates in which the Weyl alcove is the triangle bounded by $t_1=0$, $t_2=0$, and $t_1+t_2=1$. Explicitly, these coordinates are defined to be
\begin{equation}\label{eq:t-coords}
 t_1=\frac{\phi_1-\phi_2}{2\pi}\,,\qquad t_2=\frac{\phi_2-\phi_3}{2\pi}
 \,.
\end{equation}
\Cref{eq:t-coords} carries the alcove vertices to $(0,0)$, $(0,1)$, and $(1,0)$. 

Finally, for each strictly dominant weight $\lambda=(a,b)$, i.e., $a,b\geq 1$, the \textit{antisymmetric Weyl orbit function} is
\begin{equation}\label{eq:Sdef}
 \Sfun_\lambda(t)=\sum_{w\in S_3}(\det w)\,e^{2\pi i\langle w\lambda,t\rangle}
 \,,
\end{equation}
which is a sum of six plane waves over the alcove.
For instance, the first such function is
\begin{align}
    \Sfun_{(1,1)}(t) &= e^{2\pi i (t_1+t_2)} - e^{2\pi i t_1} - e^{2\pi i t_2} \\
        &+ e^{-2\pi i t_1} + e^{-2\pi i t_2} - e^{-2\pi i (t_1+t_2)} \nonumber \\
      &= -8i\,\sin(\pi t_1)\,\sin(\pi t_2)\,\sin\!\big(\pi(t_1+t_2)\big)
      \,.
\end{align}
This family of functions is closely related to the characters $\chi_{(p,q)}(\phi)$ of \suthree.
The Weyl character formula (Sec.~24.1 of Ref.~\cite{FultonHarris1991}; see also Ref.~\cite{KlimykPatera2007}) gives
\begin{align}
\label{eq:Schar}
    \chi_{(p,q)}(\phi) = i S_{(p+1,q+1)} / \Delta(\phi)
    \,.
\end{align}
Expanding the reduced wave function $\tilde \Phi$ in $S$-functions is therefore equivalent to expanding the wave function $\psi$ in characters.

Three properties of the $S$-functions are essential for us.
First, the antisymmetry
\begin{align}
    S_{\lambda}(wt) = (\det w) S_{\lambda}(t)\,, \qquad w \in S_3
\end{align}
ensures that the $S$-functions vanish on the alcove walls.
Second, the $S$-functions are electric eigenfunctions
\begin{align}
    \hat E^2 S_{(p+1,q+1)} = C_2(p,q) S_{(p+1,q+1)}.
\end{align}
Their orthogonality follows directly from the Weyl character
formula and the orthogonality of \suthree characters,
\begin{align}\label{eq:S-cts-ortho}
    \int_{\alc} \dd^2t\; \Sfun^*_{\lambda}(t)\, \Sfun_{\lambda'}(t) = 3 \delta_{\lambda,\lambda'} \,.
\end{align}
Finally, there exists a discrete Fourier transform-like structure for this family of functions, carrying the wave function from a spectral (electric) basis to a sampled group-element (magnetic) basis. 
In the \sutwo mixed basis~\cite{DAndrea:2023qnr}, this role was filled by the discrete sine transform.
On the Weyl alcove, in the singlet channel, the role is filled by the discrete orthogonality of the $S$-functions on a finite grid, which was proven for all simple Lie groups by Hrivn\'ak and
Patera \cite{HrivnakPatera2009}.
The grid of sampled alcove values and the transform are defined as follows.

\begin{figure*}[!t]
\centering
\includegraphics[width=0.7\textwidth]{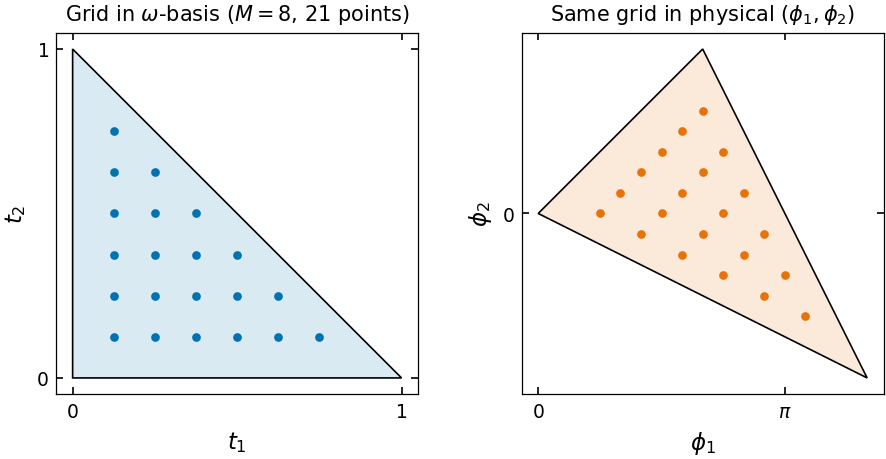}
    \caption[Hrivn\'ak--Patera interior grid]{The interior grid of the Hrivn\'ak--Patera transform, in the $\omega$-basis (left) and in eigenphase coordinates (right).}
    \label{fig:hp-grid}
\end{figure*}

First, fix as the resolution parameter an integer $M\geq 3$. Then, define the \textit{interior $M$-grid} as the points
\begin{align}\label{eq:FM-def}
    \gridM &= \Bigl\{ \tfrac{s_1}{M}\,\omega_1 + \tfrac{s_2}{M}\, \omega_2 \;\Big|\; \nonumber\\
    &\qquad\quad s_i \in \mathbb{N},\; s_0 + s_1 + s_2 = M \Bigr\} \,,
\end{align}
where $\mathbb{N} = \{1, 2, \ldots\}$. The auxiliary label $s_0$ ensures that $s_1+s_2<M$,
so that all sampled points lie strictly inside the
Weyl alcove.
The matching spectral label set is then
\begin{align}
    \labM = \bigl\{ \lambda = a\,\omega_1 + b\,\omega_2 \,\big|\, a,b\in\mathbb{N}, a+b \le M - 1 \bigr\},
\end{align}
which has the same number of elements. The interior M-grid is illustrated for resolution $M=8$ in~\cref{fig:hp-grid}.

The central result we need (Prop.~5.4 of Ref.~\cite{HrivnakPatera2009}) is the discrete orthogonality relation
\begin{align}
    &\sum_{x\in\gridM}\Sfun_{a\omega_1+b\omega_2}(x)\,
    \Sfun^*_{a'\omega_1+b'\omega_2}(x) \nonumber\\
    &\qquad\qquad = 3M^2\,\delta_{(a,b),(a',b')} \,.
    \label{eq:discrete-ortho}
\end{align}
Equivalently, the $|\gridM|\times|\labM|$ matrix
\begin{equation}
    W_{x,\lambda} = \frac{1}{\sqrt{3}\,M}\,\Sfun_\lambda(x) \,,
    \qquad x\in\gridM,\quad \lambda\in\labM \,,
    \label{eq:W-matrix}
\end{equation}
is a \emph{unitary} change of basis between position space on $\gridM$ and the spectral basis indexed by $\labM$. This is the $A_2$ Hrivn\'ak--Patera (HP) transform. It is the analog of the discrete sine transform from \sutwo.

\subsection{Truncated Hamiltonian}
\label{sec:solver}

Let $K$ be the diagonal matrix of electric eigenvalues, $K_{\lambda\lambda} = (2g^2/a)\Cas(p,q)$ for $\lambda = (p+1,q+1)$, and let $V$ be the diagonal matrix of magnetic potential values
\begin{equation}
    V_{xx} = \frac{4}{g^2 a}\Bigl(1-\cos\tfrac{\phi_1(x)}{2}
             \cos\tfrac{\phi_2(x)}{2}\cos\tfrac{\phi_1(x)+\phi_2(x)}{2}\Bigr)
\end{equation}
on the interior grid, $x \in F_M$. The Hamiltonian matrix in the spectral basis is then
\begin{equation}
    H = K + W^\dagger\, V\, W \,,
    \label{eq:H-matrix}
\end{equation}
where $W$ is the unitary HP transform~\cref{eq:W-matrix}. The truncated Hamiltonian is a Hermitian matrix of size $(M-1)(M-2)/2$, whose diagonalization gives the approximate spectrum and eigenstates of the one-plaquette singlet problem.

Since the spectral labels $\lambda=(p+1,q+1)\in\labM$ satisfy $p+q\leq M-3$, we have retained precisely the same states as an electric irrep truncation with cutoff $\Lambda=M-3$.
One might nevertheless expect the two truncated Hamiltonians to differ, since we have replaced the integrals defining the matrix elements of the magnetic potential with finite sums.
For the one-plaquette potential, however, these sums reproduce the integrals exactly, as we show in~\cref{app:convergence}.
The two truncations are therefore mathematically equivalent.
In particular, the energies obtained by diagonalizing \cref{eq:H-matrix} decrease monotonically towards the exact energies from above as $M$ increases (Proposition~\ref{prop:variational}).

Thus far, we have done nothing to alleviate the inefficiency of the irrep truncation at weak coupling.
The advantage of working in eigenphase coordinates is that we are free to adjust the sampling grid to the support of the wave function.

\subsection{Weak-coupling limit}
\label{sec:harmonic}

In this section we solve the one-plaquette problem in the weak-coupling limit, where it reduces to a 2D harmonic oscillator.
In this limit, the wave function's support shrinks to a region of width $\mathcal{O}(g)$.
Let $\hat \phi = \phi / g$, which remains $\mathcal{O}(1)$ as $g$ tends to zero.
Expanding the Hamiltonian to leading order for small $g$:
\begin{align}
    a\hat H &= \frac{2}{3}(- \hat\partial^2_1 - \hat\partial_2^2 + \hat\partial_1 \hat\partial_2 ) \nonumber\\
    &\quad + (\hat\phi_1^2 + \hat\phi_2^2 + \hat\phi_1\hat\phi_2 ) + \mathcal{O}(g^2)
    \,,
\end{align}
an anisotropic 2D harmonic oscillator.
Let
\begin{align}
   y_- = \sqrt{\frac{3}{2}} \hat\phi_2 , \quad y_+ = \frac{2\hat\phi_1+\hat\phi_2}{\sqrt{2}}
   \,.
\end{align}
In these coordinates, the Hamiltonian separates into an isotropic oscillator with frequency $\omega = \sqrt{2}$,
\begin{align}\label{eq:y-ham}
    a\hat H = -\frac{\partial^2}{\partial y_-^2}-\frac{\partial^2}{\partial y_+^2} \, + \, \frac{1}{2}(y_-^2 + y_+^2)
    \,.
\end{align}
The change of coordinates maps the alcove walls to the lines $y_+ = \sqrt{3} y_-$ and $y_+ = - \sqrt{3} y_-$, which meet at the origin at a $60^\circ$ angle.
The third alcove wall recedes to infinity in the weak-coupling limit.
In polar coordinates in the $(y_+, y_-)$ plane, the Weyl alcove lives within the $|\theta|<\pi/6$ wedge.

The Hamiltonian~\cref{eq:y-ham} separates in polar coordinates.
The Dirichlet boundary conditions at the alcove walls force the angular part to be $\sin(3k(\theta + \pi/6))$ for $k=1,2,3,\hdots$.
The energies are then those of a 2D harmonic oscillator, with the angular momentum restricted to $|m| = 3k$:
\begin{equation}\label{eq:harmonic}
 aE_{n_r,k}=\sqrt2\,(2n_r+3k+1)\,,\qquad n_r\ge0,\ k\ge1
 \,,
\end{equation}
with ground-state wave function
\begin{align}\label{eq:u0-gs}
    u_0 \propto \Re (y_+ + i y_-)^3 e^{-r^2 / (2\sqrt{2})}
    \,.
\end{align}
As in the \sutwo case~\cite{DAndrea:2023qnr}, in this limit, the energies become $g$-independent.
The low-lying spectrum is used as a point of comparison for the weak-coupling limit, as in~\cref{fig:motivation}, and guides the choice of weak-coupling truncation.

\subsection{A coupling-tracking window}
\label{sec:window}

As in the \sutwo case~\cite{Bauer:2021gek,DAndrea:2023qnr}, we shrink the sampling window to follow the wave function as $g$ decreases.
Shrinking the window imposes an artificial Dirichlet boundary condition on the reduced wave function at the far wall.
Our goal is to place this wall far enough from the origin that the Gaussian tail of the weak-coupling ground state is exponentially small and therefore this artificial Dirichlet boundary does not significantly distort the wave function.

We replace the Weyl alcove $\alc$ by a rescaled copy $\eta\alc$ anchored at the origin, with
\begin{equation}\label{eq:window}
 \eta(g)=\min(cg, \, 1)
 \,,
\end{equation}
where $c$ is a dimensionless parameter whose value we determine empirically below.

We obtain the grid $\eta F_M$ by mapping each point $x\in F_M$ to $\eta x$.
At each new grid point we evaluate the magnetic potential $V(\eta x)$.
We expand the reduced wave function in the rescaled $S$-functions $S_{\lambda}(x/\eta)$.
Only the derivative terms in the electric Casimir~\cref{eq:E2-radial-app} acquire a factor of $1/\eta^2$ under this rescaling.
The constant term is unchanged.
The diagonal entries of the kinetic energy matrix are therefore
\begin{equation}\label{eq:kin-eta}
 K_{\lambda\lambda}=\frac{2g^2}{a}\Bigl[\frac{\Cas(p,q)+1}{\eta^2}-1\Bigr].
\end{equation}
Because the $S$-functions and grid points are scaled inversely to each other, the unitary HP transform is unchanged.
The Hamiltonian is constructed exactly as in \cref{eq:H-matrix}, with $V$ and $K$ replaced by their rescaled versions.
For $\eta<1$, the sampled potential matrix is no longer guaranteed to coincide with the matrix obtained by integrating the potential between the rescaled $S$-functions.
The resulting energies need not be variational upper bounds.

To guide our choice of $c$, we return to the
weak-coupling harmonic oscillator solution
in~\cref{eq:u0-gs}.
In the rescaled coordinates $\hat\phi=\phi/g$, the sampling
domain has linear extent of order $c$, while the largest
resolved wave number is of order $M/c$.
The weak-coupling ground state is a polynomial times a Gaussian,
as is its Fourier transform.
We therefore expect the errors associated with truncating the
wave function in position and momentum space to fall off
exponentially in $c^2$ and $(M/c)^2$, respectively.
Balancing these two sources of truncation error gives
$c\propto\sqrt M$.
This is the same scaling as was observed in the $\mathrm{U}(1)$
and \sutwo cases~\cite{Macridin:2018gdw,Macridin:2018oli,Bauer:2021gek,DAndrea:2023qnr}.
In this work, we adopt the empirically determined prescription
\begin{align}\label{eq:cval}
    c=0.475\sqrt M.
\end{align}
The numerical adoption criterion is described in~\cref{sec:numerical-results}.

\subsection{Numerical results}
\label{sec:numerical-results}

The spectrum of the one-plaquette system is obtained by
numerically diagonalizing the truncated
Hamiltonian~\cref{eq:H-matrix}.
The numerical solvers were implemented in Python using NumPy and SciPy.
The spectrum as a function of coupling is shown in the
right panel of~\cref{fig:motivation}.
At weak coupling, the seven lowest energy levels approach
the harmonic spectrum~\cref{eq:harmonic}, including the
accidental degeneracy at $aE=10\sqrt{2}$ between the
states $(n_r,k)=(3,1)$ and $(0,3)$.

The main diagnostic we will use is the ground state energy.
Let $E_0$ be the true ground state energy and $E_0^{M}$ be the approximate energy obtained by diagonalization at grid parameter $M$.
We study the relative error $\varepsilon = |E_0 - E_0^M|/|E_0|$ for a range of parameters.

\begin{figure}[t]
\centering
\includegraphics[width=\columnwidth]{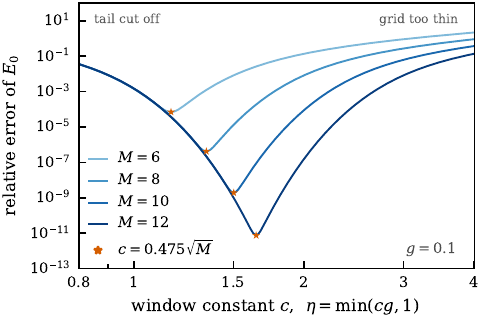}
\caption{Relative error in the one-plaquette ground-state energy as a function of the window constant $c$ at $g=0.1$.
At fixed $M$, a small window cuts off the tail of the wave function and a large window leaves too few points across the peak.
The stars mark the values of $c$ used in~\cref{sec:numerical-results}.}
\label{fig:cplateau}
\end{figure}

\begin{figure}[t]
\centering
\includegraphics[width=\columnwidth]{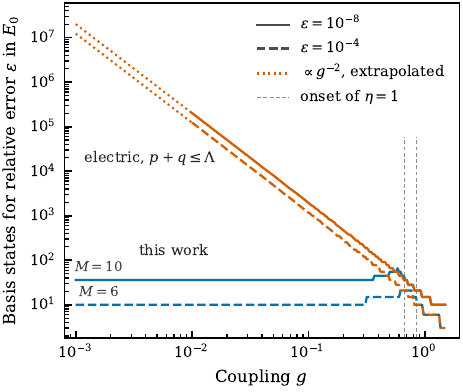}
\caption{Number of basis states required to reach a relative ground-state energy error of $10^{-8}$ (solid) or $10^{-4}$ (dashed) with the electric cutoff $p+q\leq\Lambda$ (orange) and the adaptive window (blue).
We fit $A/g^2$ to the electric basis dimensions at $0.01\leq g\leq0.03$ for each tolerance and extrapolate below $g=0.01$ (dotted).
The vertical lines mark the onset of agreement in the required dimensions on the full alcove for each tolerance.}
\label{fig:dimension}
\end{figure}

We use the result at $M=48$ and $c=4$ as our reference energy throughout~\cref{fig:cplateau,fig:dimension}.
Increasing $M$ to 56 at fixed $c$ changes this reference energy by less than one part in $10^{11}$ at each of the 125 couplings in~\cref{fig:dimension}.
The 125 couplings are logarithmically spaced in three ranges, with 16 points in $0.001\leq g\leq0.01$, 21 in $0.01\leq g\leq0.1$, and 90 in $0.1\leq g\leq1.5$, the shared endpoints being counted once.
As an independent check at $g=1$, we solve~\cref{eq:radial} by finite differences on the full alcove.
A six-neighbor stencil on 1953 interior points gives a ground-state energy within $0.1\%$ of the reference value.

To choose the coefficient of $\sqrt M$ in~\cref{eq:cval}, we scan its value at $M\in\{12,16,20,24\}$ and nine logarithmically spaced couplings from $0.01$ to $0.2$.
We require $\varepsilon<10^{-8}$ in all 36 calculations.
The value $0.475$ satisfies this criterion.
The results are not sensitive to its exact value.
\Cref{fig:cplateau} illustrates the dependence of the error on $c$ at $g=0.1$ for $M\in\{6,8,10,12\}$.

\Cref{fig:dimension} compares the required basis dimensions for two choices of precision.
For the electric basis we find the smallest cutoff $\Lambda$ that meets the tolerance.
For the adaptive window the error need not decrease monotonically with $M$.
We scan $3\leq M\leq40$ and report the smallest $M$ for which the error stays below the tolerance through the end of the scan.

At all 72 sampled couplings in the range $0.001\leq g\leq0.3$, we need 10 points ($M=6$) for a relative error below $10^{-4}$ and 36 points ($M=10$) for a relative error below $10^{-8}$.
The latter basis can in principle be encoded in six qubits.
At $g=0.01$, the weakest coupling at which we perform the electric basis calculation, the same $10^{-8}$ tolerance requires $\Lambda=634$, or $201\,930$ electric basis states.
The electric basis dimension grows approximately as $1/g^2$ over the weak-coupling range accessible to this calculation.

The electric cutoff can require fewer states at intermediate couplings.
For instance, at $g\simeq0.584$ the electric basis reaches the $10^{-8}$ tolerance with 55 states, while the adaptive prescription requires 66.
At larger $g$ the window covers the full alcove even at low resolution, and the two truncations coincide by~\cref{app:convergence}.

\begin{figure*}[t]
\centering
\includegraphics[width=0.96\textwidth]{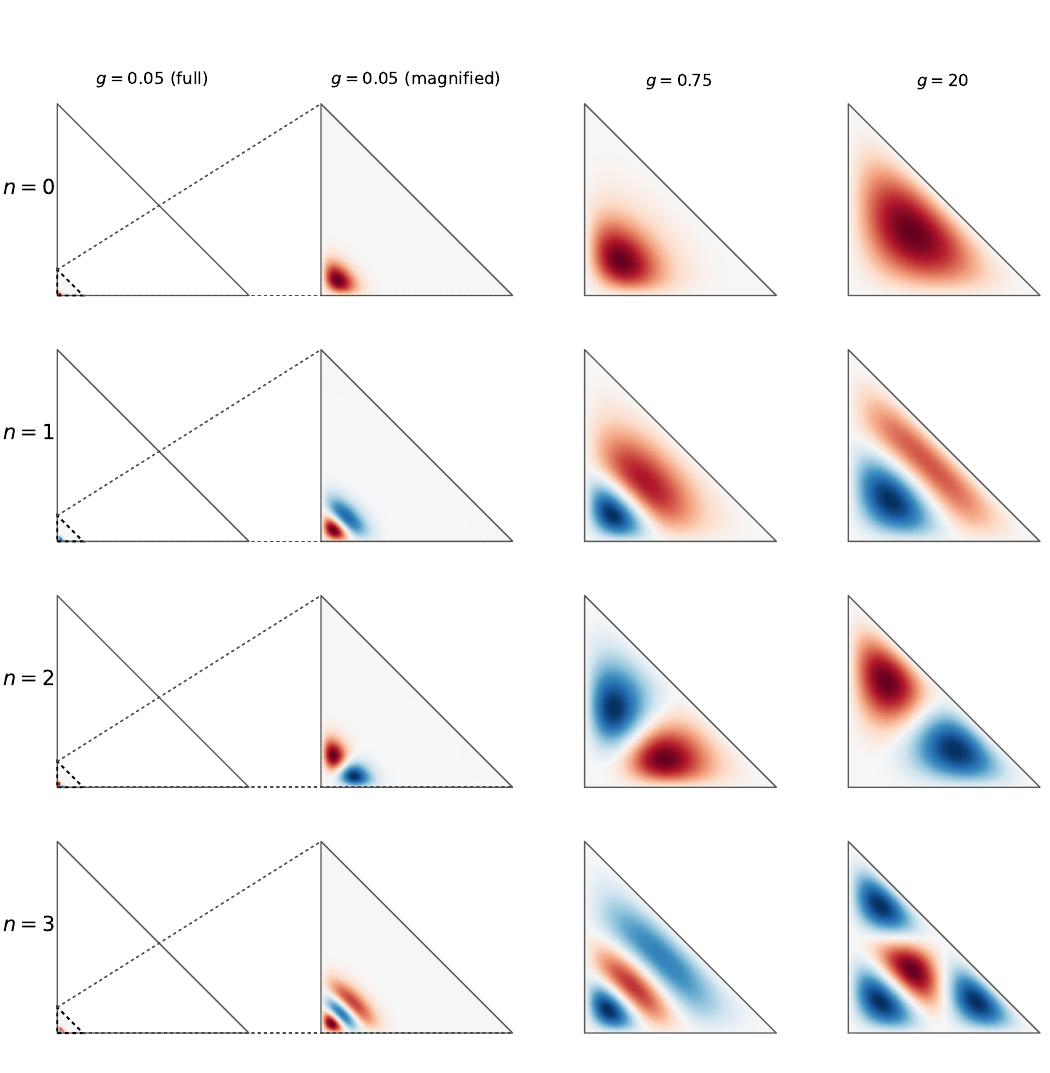}
\caption{Reduced wave functions $\tilde\Phi_n$ of the four lowest one-plaquette energy eigenstates at $M=32$.
The first two columns show the same states at $g=0.05$ on the scale of the full alcove and of the sampling window, respectively.
The window has linear extent $\eta\simeq0.134$ relative to the full alcove.
The last two columns show the full alcove at $g=0.75$ and $g=20$.
We evaluate the $S$-function expansions on a fine grid for plotting.
Red and blue indicate opposite signs, with the color scale normalized separately in each panel and the overall sign arbitrary.}
\label{fig:wavefunctions}
\end{figure*}

The first column of~\cref{fig:wavefunctions} shows how little of the alcove the four lowest states occupy at $g=0.05$.
Magnifying the sampling window in the second column reveals the nodes of the excited states.
From~\cref{eq:harmonic} we expect $(n_r,k)=(0,1),(1,1),(0,2),(2,1)$ in order of increasing energy.
The first and third excited states have one and two radial nodes, respectively, while the second has an angular node.
The wave functions spread across the alcove as $g$ increases.

In the strong-coupling limit the energy eigenstates
approach the electric eigenstates.
In particular, the third excited state approaches
the octet character $\chi_{(1,1)}$, and its reduced
wave function is therefore proportional to
$S_{(2,2)}(t)=S_{(1,1)}(2t)$
by~\cref{eq:Schar}.
The four smaller triangles visible in the bottom
right panel of~\cref{fig:wavefunctions} are thus
rescaled copies of the strong-coupling ground-state
wave function, up to an overall sign in each triangle.
At $g=0.75$, by contrast, the squared overlap of the third excited state with the octet character is only about 11\%, and this structure is not yet visible.

\section{Operator matrix elements}
\label{sec:ops}

The one-plaquette system studied in~\cref{sec:oneplaq} required only matrix elements between $\hat L=0$ states.
For larger systems, this is no longer the case.
Although the gauge-fixed Hamiltonian is invariant under simultaneous conjugation of all loop variables, it is generally not invariant under independent conjugation of each loop.
For instance, the term proportional to $\hat E_{R,1}^a \hat E_{R,2}^a$ in the two-plaquette Hamiltonian~\cite{Grabowska:2024emw,Froland:2025bqf} couples the eigenframe degrees of freedom of the two loops, as in \cref{eq:two-Q}.
Even a two-plaquette system requires matrix elements of the electric-field operators between states of different conjugation irreps.

To simplify the calculation, we begin by decomposing the loop and electric-field operators into irreducible tensor operators under the transformations generated by $\hat L^a$.
An \suthree generalization of the Wigner--Eckart theorem~\cite{deSwart:1963pdg} then determines the dependence of the matrix elements on the $\alpha=(I,I_3,Y)$ quantum numbers through Clebsch--Gordan coefficients.
Throughout this section, $\alpha$ labels states, and $A$ labels the eight spherical components of an octet tensor operator (listed in \cref{tab:spherical}).

\subsection{The loop operator}

Under the conjugation generated by $\hat L^a$, the row index of $\hat X$ transforms as a triplet, and the column index transforms as an antitriplet.
Its nine entries decompose as
$\mathbf3\otimes\bar{\mathbf3}=\mathbf1\oplus\mathbf8$, with explicit decomposition into scalar $\hat S$ and octet $\hat X^a$
\begin{gather}\label{eq:Xdecomp}
 \hat X=\hat S\,I+\hat X^aT^a\,,\quad
 \hat S=\tfrac13\Tr\hat X\,,\nonumber \\
 \hat X^a=2\Tr(T^a\hat X)
 \,.
\end{gather}
We refer to the $\hat X^a$ as the Cartesian components of the octet, by analogy with the Cartesian components of an SO(3) vector operator.
The spherical components are the expansion coefficients in a Cartan--Weyl basis $T_A$ of the algebra, labeled by $A=(I,I_3,Y)$ and orthonormal under $2\Tr(T_A^\dagger T_B)=\delta_{AB}$, giving
\begin{equation}\label{eq:spherical}
 \hat X=\hat S\,I+\sum_A\hat X_A\,T_A\,,\qquad \hat X_A=2\Tr(T_A^\dagger\hat X)
 \,.
\end{equation}
For example, $T_{(1,+1,0)}=-(T^1+iT^2)/\sqrt2$ is proportional to the isospin raising operator.
The Cartesian and spherical components are thus related by a unitary change of basis, given in \cref{tab:spherical}.

\begin{table*}[t]
\centering
\begin{tabular}{llcc}
\toprule
& & \multicolumn{2}{c}{$\hat X_A$ in terms of} \\
\cmidrule(lr){3-4}
Multiplet & $A=(I, I_3, Y)$ & matrix entries $\hat X_{ij}$ & Cartesian components $\hat X^a$ \\
\midrule
$\pi$   & $(1, +1, 0)$ & $-\sqrt{2}\,\hat X_{12}$ & $-\tfrac{1}{\sqrt2}\bigl(\hat X^1 - i\hat X^2\bigr)$ \\
        & $(1, 0, 0)$  & $\hat X_{11} - \hat X_{22}$ & $\hat X^3$ \\
        & $(1, -1, 0)$ & $\sqrt{2}\,\hat X_{21}$ & $\tfrac{1}{\sqrt2}\bigl(\hat X^1 + i\hat X^2\bigr)$ \\[3pt]
$\eta$  & $(0, 0, 0)$  & $\tfrac{1}{\sqrt{3}}\bigl(\hat X_{11} + \hat X_{22} - 2\hat X_{33}\bigr)$ & $\hat X^8$ \\[3pt]
$K$     & $(\tfrac12, +\tfrac12, +1)$ & $-\sqrt{2}\,\hat X_{13}$ & $-\tfrac{1}{\sqrt2}\bigl(\hat X^4 - i\hat X^5\bigr)$ \\
        & $(\tfrac12, -\tfrac12, +1)$ & $-\sqrt{2}\,\hat X_{23}$ & $-\tfrac{1}{\sqrt2}\bigl(\hat X^6 - i\hat X^7\bigr)$ \\[3pt]
$\bar K$ & $(\tfrac12, +\tfrac12, -1)$ & $-\sqrt{2}\,\hat X_{32}$ & $-\tfrac{1}{\sqrt2}\bigl(\hat X^6 + i\hat X^7\bigr)$ \\
        & $(\tfrac12, -\tfrac12, -1)$ & $\sqrt{2}\,\hat X_{31}$ & $\tfrac{1}{\sqrt2}\bigl(\hat X^4 + i\hat X^5\bigr)$ \\
\bottomrule
\end{tabular}
\caption[Spherical components of the loop operator]{Conversion table for the eight independent components of the loop operator between three bases: the spherical components $\hat X_A$, its matrix entries $\hat X_{ij}$, and its Cartesian components $\hat X^a=2\Tr(T^a\hat X)$.
We use the spherical generators of Hecht (Table~1 of Ref.~\cite{Hecht:1965foo}).}
\label{tab:spherical}
\end{table*}
The scalar piece is proportional to the trace of $\hat X$, in other words, to the character
\begin{align}
    \hat S = \tfrac{1}{3} \chi_{(1,0)}(\phi)
    \,.
\end{align}
It is a function of eigenphases alone, i.e. a class function.
Multiplication by a character acts simply on a class function expanded in characters:
\begin{equation}
    \chi_{(1,0)}\,\chi_{(p,q)} = \chi_{(p+1,q)} + \chi_{(p-1,q+1)} + \chi_{(p,q-1)}
    \,,
\end{equation}
where terms with a negative label are omitted, and $\chi_{(0,1)}\chi_{(p,q)}$ follows by conjugation.
In the electric basis, the plaquette term $\mathrm{Re}\,\mathrm{tr}\,U \propto \chi_{(1,0)} + \chi_{(0,1)}$ is therefore a nearest-neighbor hopping on the lattice of irreps $(p,q)$.
This is the SU(3) analogue of the quantum rotor, where $\chi_m = e^{im\theta}$ and $\cos\theta = (\chi_1 + \chi_{-1})/2$ hops $m \to m \pm 1$.

The strategy for computing matrix elements, here and for the electric operators in \cref{sec:electric}, is to write each operator in the same factorized form as the mixed basis: functions of the eigenphases times harmonics $\Y^R_{\alpha;I_0}(V)$.
Matrix elements then reduce to integrals over the group of products of three harmonics, which can be evaluated in closed form.
Unlike $\hat S$, the octet components depend on $V$ as well as on $\phi$, so this decomposition must be done explicitly.
The needed decomposition is
\begin{equation}\label{eq:XA}
 X_A(\phi,V)=\frac{1}{\sqrt2}\sum_{k=1}^3e^{i\phi_k}\sum_{J=0,1}
 T^J_{kk}\,\Y^{(1,1)}_{A;J}(V)
 \,,
\end{equation}
where $T^{J=1}\equiv T^3$ and $T^{J=0}\equiv T^8$ are the two zero-weight
generators, labeled by the isospin $J$ of the corresponding zero-weight state
of the octet rather than by their Gell--Mann index. Their diagonal entries are
$T^{J=1}_{kk}=\tfrac12(1,-1,0)$ and $T^{J=0}_{kk}=\tfrac1{2\sqrt3}(1,1,-2)$
for $k=1,2,3$.

\subsection{Wigner--Eckart theorem}
\label{sec:WE}
 
The decomposition \cref{eq:XA} of $\hat X_A$ still leaves a large number of matrix elements to evaluate.
Already for
$R=R'=(2,2)$ there are nominally $5832$ matrix elements
to compute for each pair of inner-multiplicity labels
$I_0,I_0'$. The Wigner--Eckart theorem allows us to
determine all $5832$ from just two reduced matrix elements
and known Clebsch--Gordan coefficients. The vanishing of
most of these matrix elements follows immediately from
the Clebsch--Gordan selection rules.
The theorem splits each matrix element into a Clebsch-Gordan factor, which carries all of the dependence on $(\alpha',A,\alpha)$, and a reduced matrix element, which carries the remaining dependence.
 
The \sutwo version is familiar from the quantum mechanics of rotations: for a vector operator $\hat V_q$, the matrix element $\bra{j'm'}\hat V_q\ket{jm}$ equals the Clebsch--Gordan coefficient $\langle jm;1q|j'm'\rangle$ times a reduced matrix element $\langle j'\|V\|j\rangle$ that does not depend on $m$, $m'$ or $q$.
The \suthree version of this theorem replaces the vector by the octet.
For any operator whose eight components $\hat O_A$ transform as an octet under $\hat L^a$ (including $\hat X_A$ and the electric operators),
\begin{equation}\label{eq:WE}
 \begin{aligned}
 \bra{R'\alpha'I_0'}\hat O_A\ket{R\alpha I_0}
 &=\sum_\rho\cg{R\,\alpha;\,\mathbf8\,A}{R'\,\alpha'}_\rho\\
 &\qquad\times\RME^{O;\,R'I_0'\leftarrow RI_0}_\rho 
 \,,
 \end{aligned}
\end{equation}
where $\cg{R\,\alpha;\,\mathbf8\,A}{R'\,\alpha'}_\rho$ is an \suthree Clebsch--Gordan coefficient for the coupling $R\otimes\mathbf8\to R'$, in the phase convention of de Swart~\cite{deSwart:1963pdg}, and the reduced matrix element $\RME_\rho$ is independent of $\alpha'$, $A$ and $\alpha$.
 
There are a few features of \cref{eq:WE} that have no counterpart in the \sutwo statement.
First, \suthree is not simply reducible: a given $R'$ may occur more than once in $R\otimes\mathbf8$.
The most familiar instance is $\mathbf8\otimes\mathbf8$, which contains two octets, coupled by the antisymmetric structure constants $f^{abc}$ and by the symmetric constants $d^{abc}$, respectively.
An additional label $\rho$ is needed in order to distinguish between the copies of $R'$, as appears in \cref{eq:WE}.
This index is sometimes referred to in the literature as an \textit{outer multiplicity}~\cite{deSwart:1963pdg,Herko:2025pqw}.
Secondly, the zero-weight labels $I_0$ and $I_0'$, which also have no \sutwo analog, are untouched by $\hat L^a$, so they enter into the reduced matrix element $\mathcal{M}$ and are not stripped off by the theorem.
For $R=R'=(2,2)$, the two reduced matrix elements mentioned above are those with $\rho=1,2$.

A product of representation matrices decomposes by the Clebsch--Gordan series~\cite{deSwart:1963pdg,DattaMajumdar:1973djd},
\begin{equation}\label{eq:Dproduct}
 \begin{aligned}
 D^R_{\alpha\beta}(V)\,D^{\mathbf8}_{AB}(V)
 ={}&\sum_{R'',\rho}\ \sum_{\alpha'',\beta''}
 \cg{R\,\alpha;\,\mathbf8\,A}{R''\,\alpha''}_\rho\\
 &\times\cg{R\,\beta;\,\mathbf8\,B}{R''\,\beta''}_\rho\,
 D^{R''}_{\alpha''\beta''}(V)
 \,,
 \end{aligned}
\end{equation}
with real coefficients in the de Swart convention.
Inserting \cref{eq:XA} into the inner product over the flag manifold, orthonormality \cref{eq:Y-ortho} selects $R''=R'$, $\alpha''=\alpha'$ and $\beta''=I_0'$.
We can read off the left Clebsch--Gordan coefficient $(\alpha,A,\alpha')$ as the Wigner--Eckart factor appearing in \cref{eq:WE}; everything that remains makes up the reduced matrix element, which we abbreviate $\RME^X_\rho$:
\begin{equation}\label{eq:ck}
 \begin{aligned}
 \RME^X_\rho&=\sum_{k=1}^3c^\rho_k\,e^{i\phi_k},\\
 c^\rho_k&=2\sqrt{\frac{d_R}{d_{R'}}}\sum_{J=0,1}T^J_{kk}\,
 \cg{R\,I_0;\,\mathbf8\,J}{R'\,I_0'}_\rho 
 \,.
 \end{aligned}
\end{equation}
Because both Clebsch--Gordan coefficients descend from the same decomposition \cref{eq:Dproduct}, they must share one basis for the multiplicity label $\rho$. The resulting matrix elements are independent of the choice of orthonormal multiplicity basis, provided the same basis is used for both coefficients.
For the loop operator, then, the reduced matrix elements
are trigonometric polynomials in the
eigenphases, with coefficients $c^\rho_k$ that
need only be computed once for each
$(R,I_0;R',I_0';\rho)$.

A useful selection rule follows immediately
from~\cref{eq:WE}.
For a matrix element of an octet operator to be
nonzero, $R'$ must occur in the tensor product
$R\otimes\mathbf8$.
Writing $R=(r,s)$ and $R'=(r',s')$, the difference
$(r'-r,s'-s)$ must therefore be one of the seven
distinct weights of the octet:
\begin{equation*}
\begin{tikzpicture}[baseline=-0.6ex,
    every node/.style={fill=white,inner sep=2pt}]
  \foreach \k in {0,...,5}
    \coordinate (w\k) at (60*\k:1.65cm);
  \draw[black!35,thin]
    (w0)--(w1)--(w2)--(w3)--(w4)--(w5)--cycle
    (w0)--(w3) (w1)--(w4) (w2)--(w5);
  \node at (0,0) {$(0,0)$};
  \node at (w0) {$(2,-1)$};
  \node at (w1) {$(1,1)$};
  \node at (w2) {$(-1,2)$};
  \node at (w3) {$(-2,1)$};
  \node at (w4) {$(-1,-1)$};
  \node at (w5) {$(1,-2)$};
\end{tikzpicture}
\end{equation*}
Thus, an octet operator can only connect an irrep
to itself and its six nearest neighbors on the
lattice of triality-zero irreps.

\subsection{Electric operators}
\label{sec:electric}

The left and right electric field operators both transform as octets under conjugation, so the Wigner--Eckart theorem \cref{eq:WE} applies.
With the definitions
\begin{equation}\label{eq:ELdef}
 \begin{aligned}
 (\EL^a\psi)(U)&=i\dv{\theta}\psi\bigl(e^{-i\theta T^a}U\bigr)\Big|_{\theta=0}\,,\\
 (\ER^a\psi)(U)&=i\dv{\theta}\psi\bigl(Ue^{-i\theta T^a}\bigr)\Big|_{\theta=0}\,,
 \end{aligned}
\end{equation}
which reproduce the commutators \cref{eq:comm}, we state the reduced matrix elements here and describe their structure; supporting derivations are given in \cref{app:electric}.

A left translation $U\mapsto e^{-i\theta T^a}U$ causes a shift to both the eigenvalues and the eigenframe of $U$.
The reduced matrix element accordingly has two terms,
\begin{align}\label{eq:Erme}
 \RME^{E_L}_\rho&=-\frac{i}{2}\sum_kc^\rho_k\,\mathcal D_k+\mathcal V^L_\rho(\phi)\,,
 \\
 \mathcal D_k&=\partial_{\phi_k}-\partial_{\phi_k}\!\log\Delta 
 \,,\nonumber
\end{align}
understood as an operator on the reduced wave functions $\tilde\Phi^R_{\alpha;I_0}(\phi)$ of \cref{eq:expansion}.
The sum runs over $k=1,2,3$.
Although the three phases are constrained by $\phi_1+\phi_2+\phi_3=0$, the expression is well defined because $\sum_kc^\rho_k=0$.

The first term is the eigenphase shift.
Its coefficients $c^\rho_k$ are the same as those of the loop operator, \cref{eq:ck}.
The second term is the eigenframe rotation,
\begin{align}\label{eq:Vrot}
 \mathcal V^L_\rho(\phi)&=-\frac12\sqrt{\frac{d_R}{d_{R'}}}
 \sum_{i\ne j}\Gamma_{ij}(\phi)\,\mathcal K^{\rho}_{ij} \,,
 \\
 \Gamma_{ij}&=\frac{e^{i\phi_j}}{e^{i\phi_i}-e^{i\phi_j}} \,,\nonumber
\end{align}
with
\begin{equation}\label{eq:Krot}
 \mathcal K^\rho_{ij}=\sum_{\mu,\nu}s^\mu_{ij}\,s^\nu_{ji}\sum_{n\in R}\bigl(T^\mu_R\bigr)_{nI_0}\,
 \cg{R\,n;\,\mathbf8\,\nu}{R'\,I_0'}_\rho \,.
\end{equation}
Here $s^\mu_{ij}=2\Tr(T_\mu^\dagger E_{ij})$ are the spherical components of the matrix unit $E_{ij}=\ket i\bra j$, and $T^\mu_R$ is the spherical generator $T_\mu$ in the representation $R$.
Like $c^\rho_k$, $\mathcal K^\rho_{ij}$ is purely group-theoretic, and is computed once for each $(R,I_0;R',I_0';\rho)$.
The rotation term contains no derivative operators and therefore it is purely a function of the eigenphases.
Both terms obey the selection rule of the loop operator, $R'\in R\otimes\mathbf8$.

The kernel $\Gamma_{ij}$ has a pole where the eigenvalues $e^{i\phi_i}$ and $e^{i\phi_j}$ coincide.
When two eigenvalues nearly coincide, the corresponding eigenvectors are poorly determined, and a small perturbation of $U$ rotates them by a large amount.
On the walls of the alcove, $\Gamma_{ij}$ and $\partial_{\phi_k}\log\Delta$ both diverge.
This is the same coordinate singularity that was pointed out in~\cref{sec:geometry}. 
Regularity at the walls in all channels is treated in the companion paper~\cite{DAndrea2026paper2}.

The right electric field's matrix elements follow quickly. It has the same eigenphase shift as the left electric field, and its rotation term follows from \cref{eq:Vrot} by the replacement
\begin{equation}\label{eq:GammaR}
 \Gamma_{ij}\;\longrightarrow\;\frac{e^{i\phi_i}}{e^{i\phi_i}-e^{i\phi_j}}
 =\Gamma_{ij}+1 
 \,.
\end{equation}
For the charge operator $\hat L^a=\ER^a-\EL^a$, the eigenphase shifts cancel and the rotation kernel becomes $(\Gamma_{ij}+1)-\Gamma_{ij}=1$.
The $\hat{L}^a$ operator contains no derivatives with respect to $\phi$, nor any $\phi$ dependence at all.

Contracting these matrix elements gives the electric Casimir, but assembling a product of two first-order operators with singular kernels is cumbersome.
The next subsection instead obtains $\hat E^2$ directly from the metric on \suthree (\cref{app:casimir}).

\subsection{Electric Casimir}
\label{sec:casimir}

The electric Casimir $\hat E^2$ commutes with $\hat L^a$, so it is a scalar under conjugation.
By Schur's lemma it is diagonal in $R$ and $\alpha$ and carries no outer multiplicity.
It acts only on the eigenphases and the isospin index $I_0$.
Its explicit form follows from the metric on \suthree (\cref{app:casimir}; see also Ch.~II of Ref.~\cite{Helgason1984}).
On a reduced wave function $\tilde\Phi = \Delta\psi$ it acts as
\begin{equation}\label{eq:E2-gen}
 \begin{aligned}
 \hat E^2 ={}& \Bigl[\tfrac{1}{3}\bigl(-\partial_1^2-\partial_2^2+\partial_1\partial_2\bigr)-1\Bigr]\\
 &+\sum_{i<j}\frac{\bigl(\hat E^{1}_{V,ij}\bigr)^2+\bigl(\hat E^{2}_{V,ij}\bigr)^2}{4\sin^2\bigl(\frac{\phi_i-\phi_j}{2}\bigr)} 
 \,.
 \end{aligned}
\end{equation}
The first term is exactly the $\hat E^2$ that appeared in the one-plaquette problem of Ref.~\cite{Ligterink:2000ug}.
The second term, which is not present in the one-plaquette problem, is a centrifugal term involving derivatives with respect to the eigenframe coordinates.

For each pair of eigenvectors $i$ and $j$, the operators
$\hat E^k_{V,ij}$ generate right translations of the
eigenframe,
\begin{align}
    V\mapsto V e^{-i\theta\,t^k_{(ij)}}
    \,,
\end{align}
corresponding to \sutwo transformations acting on
the $i$th and $j$th columns of $V$ (see~\cref{app:casimir}).
The generators $t^k_{(ij)}$ are obtained by placing
the matrices $\tfrac12\sigma^k$, $k=1,2,3$, in the
entries marked $\bullet$,
\begin{equation}\label{eq:t-generators}
 \setlength{\arraycolsep}{1.5pt}
 t^k_{(12)}\!:\begin{pmatrix} \bullet & \bullet & 0 \\ \bullet & \bullet & 0 \\ 0 & 0 & 0\end{pmatrix},\,
 t^k_{(23)}\!:\begin{pmatrix} 0 & 0 & 0 \\ 0 & \bullet & \bullet \\ 0 & \bullet & \bullet\end{pmatrix},\,
 t^k_{(13)}\!:\begin{pmatrix} \bullet & 0 & \bullet \\ 0 & 0 & 0 \\ \bullet & 0 & \bullet\end{pmatrix}
 \,.
\end{equation}
The three \sutwo subalgebras corresponding to
$(12)$, $(23)$ and $(13)$ are conventionally
associated with isospin, $U$-spin and $V$-spin,
respectively.

Since these transformations act on $V$ from the right,
their generators act on the right index of the
flag-manifold harmonics,
\begin{equation}\label{eq:EV-action}
 \hat E^{k}_{V,ij}\,\Y^R_{\alpha;I_0}(V)
 =\sqrt{d_R}\sum_n D^R_{\alpha n}(V)\,
 \bigl(t^k_{(ij),R}\bigr)_{nI_0}
 \,,
\end{equation}
where $t^k_{(ij),R}$ is the generator $t^k_{(ij)}$
in the representation $R$.

A useful simplification follows from the fact that
the right index $I_0$ labels a zero-weight state.
Since $t^3_{(ij)}$ is diagonal for each of the three
subalgebras, $\hat E^3_{V,ij}$ annihilates every
flag-manifold harmonic.
We can therefore add $(\hat E^3_{V,ij})^2$ to the
numerator of the centrifugal term in~\cref{eq:E2-gen},
completing the quadratic Casimir of the corresponding
\sutwo subalgebra.

This Casimir preserves the zero-weight subspace.
Denoting its restriction to this subspace by
$\mathcal T^R_{ij}$, we obtain
\begin{equation}\label{eq:E2}
 \begin{aligned}
 \hat E^2\,\tilde\Phi^R_{\alpha;I_0}
 ={}& \Bigl[\tfrac13\bigl(-\partial_1^2-\partial_2^2+\partial_1\partial_2\bigr)-1\Bigr]
   \tilde\Phi^R_{\alpha;I_0}\\
 &+ \sum_{i<j}\frac{1}{4\sin^2\bigl(\frac{\phi_i-\phi_j}{2}\bigr)}
   \bigl(\mathcal T^R_{ij}\bigr)_{I_0I_0'}\,\tilde\Phi^R_{\alpha;I_0'}
   \,,
 \end{aligned}
\end{equation}
where $I_0'$ is summed.
For $R=(r,s)$, the matrices $\mathcal T^R_{ij}$
are real and symmetric, with dimension equal to
the number of zero-weight states, $\min(r,s)+1$.
We give a few examples below.

For example, the first few $\mathcal T^{R}_{ij}$ are:
\vspace{10px}

\paragraph{Singlet (0,0)} For the singlet, there is only one state and it is zero-weight, so $\mathcal T^{(0,0)}_{ij}=0$.

\vspace{10px}

\paragraph{Fundamental (1,0)} For the fundamental, there is no zero-weight state, so it cannot appear (not triality zero).

\vspace{10px}

\paragraph{Adjoint (1,1)} This is the first non-trivial case, with two zero-weight states with isospins $I_0=0,1$. The isospin Casimir restricted to this space acts as $I_0(I_0+1)$, so
\begin{equation}\label{eq:T2-octet}
 \mathcal T^{(1,1)}_{12} = \begin{pmatrix} 0 & 0 \\ 0 & 2\end{pmatrix}
 \,.
\end{equation}
The $U$-spin and $V$-spin Casimirs $\mathcal T^{(1,1)}_{23}$ and $\mathcal T^{(1,1)}_{13}$ are the ``same'' matrix (eigenvalues 0 and 2), but conjugated by $60^\circ$ rotations:
\begin{equation}\label{eq:UV2-octet}
 \mathcal T^{(1,1)}_{23} = \begin{pmatrix} \tfrac32 & -\tfrac{\sqrt{3}}{2} \\ -\tfrac{\sqrt{3}}{2} & \tfrac12\end{pmatrix}, \qquad
 \mathcal T^{(1,1)}_{13} = \begin{pmatrix} \tfrac32 & \tfrac{\sqrt{3}}{2} \\ \tfrac{\sqrt{3}}{2} & \tfrac12\end{pmatrix}
 \,.
\end{equation}
Higher matrices can be constructed systematically using \texttt{ndsu3lib}~\cite{Herko:2025pqw}.

\vspace{10px}

\subsubsection*{Numerical implementation and validation}

We have performed several numerical checks of the operator
matrix elements derived in this section.
For selected representations, the matrix
elements of the loop operator were checked against direct numerical
integration over the group with respect to the Haar measure.
We similarly checked the electric-field matrix elements
against finite-difference implementations of~\cref{eq:ELdef}.
The \suthree Clebsch--Gordan coefficients used in these
checks were computed using
\texttt{ndsu3lib}~\cite{Herko:2025pqw}.\footnote{
The correspondence between the canonical basis labels
of \texttt{ndsu3lib} and those used in this work is
$\Lambda=I$, $M_\Lambda=I_3$ and $\epsilon=-3Y$.}

\subsection{The multi-plaquette Hamiltonian}
\label{sec:multi-plaquette}

For a lattice with $N$ independent loop variables, we employ the mixed basis on each loop separately, as described in~\cref{sec:basis}.
The gauge-fixed magnetic Hamiltonian consists of traces of products of loop operators and their Hermitian conjugates.
For example, using~\cref{eq:Xdecomp}, we have
\begin{align}
    \Tr \hat X_1 &= 3\hat S_1 \,,\\
    \Tr\bigl(\hat X_2^\dagger \hat X_1\bigr)
    &= 3\hat S_2^\dagger \hat S_1
    + \tfrac12 \sum_a \hat X_2^{a\dagger}\hat X_1^a
    \,.
\end{align}
Similar expressions can be obtained for products of more than two loop operators.

The electric Hamiltonian consists of electric Casimirs and contractions of left and right electric fields, as in the two-plaquette example of~\cref{eq:two-Q}.
Since operators acting on distinct loops act on separate factors of the tensor product Hilbert space, their matrix elements factorize into products of the single-loop matrix elements derived in this section.

Finally, the residual Gauss's law requires
\begin{equation}
    \left(\sum_{\kappa=1}^N \hat L_\kappa^a\right)
    \ket{\Psi_{\text{physical}}}=0
    \,.
\end{equation}
In the mixed basis this amounts to coupling the conjugation irreps $R_1,\ldots,R_N$ to a singlet, independently of the eigenphase coordinates and the inner-multiplicity labels $I_0$.
The resulting representation of the gauge-fixed Hamiltonian is exact.
The truncation of this representation for multi-plaquette systems is the subject of the companion paper~\cite{DAndrea2026paper2}.

\section{Conclusion}
\label{sec:concl}

This paper generalizes the mixed basis construction for \sutwo lattice gauge theory to the gauge group \suthree.
Much of the \sutwo mixed basis formulation presented in~\cite{DAndrea:2023qnr} made use of the close relation between the \sutwo and $\mathrm{SO}(3)$ groups, allowing one to draw on geometrical insights from rotations of rigid bodies.
However, the physical motivation for treating the radial and angular degrees of freedom differently had very little to do with the particular choice of gauge group.

Much of the difficulty in generalizing the mixed basis comes from identifying which features of the \sutwo construction are essential to its success, and which are fortunate consequences of the mathematical structure of \sutwo.
For instance, the decomposition of an \sutwo group element into an axis and angle of rotation is convenient because it separates the degrees of freedom which transform under conjugation from those which do not.
Once expressed in these terms, the generalization to \suthree is readily apparent: the group element must be diagonalized.

The construction of a truncated Hamiltonian in the mixed basis proceeds in two steps.
In a first step one expands the eigenframe dependence of the wave function in irreducible representations of \suthree acting by conjugation, retaining the eigenphases as continuous coordinates.
This first step is only a change of basis.
In this work we carry out this construction for an arbitrary number of loops and derive closed-form expressions for the matrix elements of the loop operator, the left and right electric fields, and the electric Casimir between general mixed basis states.
Together these provide an exact representation of the gauge-fixed Hamiltonian.

In a second step one truncates the eigenphase and eigenframe degrees of freedom independently.
The one-plaquette problem is particularly well suited to studying the digitization of the eigenphase coordinates, since Gauss's law eliminates the eigenframe dependence entirely.
Interestingly, upon construction of a discrete Fourier transform on the full Weyl alcove and digitization of the Hamiltonian, one recovers exactly the electric irrep truncation with which we began.
This is the content of~\cref{sec:solver,app:convergence}.
The utility of the mixed basis lies in the freedom it affords one to depart from this truncation.
In this work we exercise this freedom by adjusting the region of eigenphase space over which we sample the wave function.
For the one-plaquette problem at $g=0.01$, the number of basis states required to obtain a relative ground-state energy error below $10^{-8}$ is reduced from $201\,930$ to just $36$.

The one-plaquette problem is also a rather forgiving test of the mixed basis as a whole.
On larger lattices, the relative orientations of the eigenframes become physical degrees of freedom, and several important questions arise.
The first is how many flag-manifold harmonics must be retained to describe the system, and how this number depends on the coupling and the size of the lattice. 
A second, equally important question is how one can estimate the error incurred by discarding higher conjugation irreps.

We take up these questions in a companion paper~\cite{DAndrea2026paper2}.
The extension to multiple plaquettes also leads us to reconsider the digitization of the eigenphase coordinates.
The spectral expansion employed for the single plaquette takes advantage of the simple transformation law of the reduced singlet wave function under permutations of the eigenvalues.
As we have seen in~\cref{eq:channel-law}, this transformation law is considerably richer in the general case.
Accommodating this symmetry leads us to a different choice of spectral basis.
We also find in the companion paper that the selection rules derived in~\cref{sec:WE}, in addition to simplifying the calculation of the Hamiltonian matrix elements, provide a means of quantifying the error associated with the truncation of the flag-manifold harmonics.

There is considerable freedom in how one chooses to exploit the localization of the wave function at weak coupling, and we do not claim that the particular prescription studied here is optimal.
A more general observation, common to the \sutwo and \suthree constructions, concerns the role of the generator of conjugation.
The same operator which measures the color charge carried by a loop distinguishes the degrees of freedom in which the wave function localizes from those describing the orientation of the loop.
It also provides the quantum numbers in which to expand the eigenframe dependence of the wave function, and determines how the loop variables couple to form physical states.
This observation underlies the mixed basis construction.

\begin{acknowledgments}
We thank Christopher Kane, Neel Modi, and Michael Wagman for discussions.
This work was supported by the U.S.~Department of Energy, Office of Science under contract DE-AC02-05CH11231, primarily through Quantum Information Science Enabled Discovery (QuantISED) for High Energy Physics and Outpost (KA2401032). DMG is supported, in part, 
by U.S. Department of Energy, Office of Science, Office of Nuclear Physics, InQubator for Quantum Simulation (IQuS)\footnote{\url{https://iqus.uw.edu}} under Award Number DOE (NP) Award DE-SC0020970 via the program on Quantum Horizons: QIS Research and Innovation for Nuclear Science\footnote{\url{https://science.osti.gov/np/Research/Quantum-Information-Science}}.
DMG is also supported, in part, by the Department of Physics\footnote{\url{https://phys.washington.edu}}
and the College of Arts and Sciences\footnote{\url{https://www.artsci.washington.edu}} at the University of Washington.

\subsubsection*{AI use disclosure}

Claude (Anthropic, multiple models) and Codex (OpenAI, multiple models) were used in the preparation of this work. These tools generated much of the numerical and plotting code under the authors' direction, from existing implementations, mathematical derivations and specifications provided by the authors. They also assisted with literature review, algebraic calculations, and drafting and revising the manuscript from the authors' notes and outlines. These tools also assisted in writing the plotting and illustration code for~\cref{fig:motivation,fig:alcove_tiling,fig:alcove,fig:density,fig:a2-roots,fig:hp-grid,fig:cplateau,fig:dimension,fig:wavefunctions}, following the authors' specifications. The authors verified the resulting figures against the underlying calculations and mathematical definitions. The authors checked the mathematical results through independent derivations and computational cross-checks, and validated the numerical implementation against analytical limits and independent calculations. The authors reviewed and revised the manuscript and take full responsibility for its contents.

\end{acknowledgments}
\bibliographystyle{apsrev4-1}
\bibliography{refs}
\clearpage

\onecolumngrid
\appendix
\crefalias{section}{appendix}

\section{Electric Casimir in eigenvalue-eigenframe coordinates}
\label{app:casimir}

This appendix derives the electric Casimir from the group metric, including the eigenphase part of the electric Casimir,~\cref{eq:radial}, and the centrifugal term of~\cref{eq:E2-gen}, following Ref.~\cite{Ligterink:2000ug}; see also Ch.~II of Ref.~\cite{Helgason1984}.

\subsection{Casimir as a Laplace--Beltrami operator}

The electric Casimir $\hat E^2=\hat E^a\hat E^a$ is proportional to the Laplace--Beltrami operator $\nabla^2_{\text{LB}}$ of the bi-invariant group metric
\begin{align}\label{eq:ds^2}
    \dd s^2 = \tfrac{1}{2} \Tr(\dd U^\dagger \dd U)
    \,.
\end{align}
To fix the constant of proportionality, consider a small translation of an arbitrary point, $U\mapsto e^{i\theta^aT^a}U$.
To second order in $\theta$, $\dd s^2=\tfrac12\Tr(T^aT^b)\,\dd\theta^a\dd\theta^b=\tfrac14\,\dd\theta^a\dd\theta^a$, so $\nabla^2_{\text{LB}}=4\,\partial_{\theta^a}\partial_{\theta^a}$ at that point.
At the same point, \cref{eq:ELdef} gives $\EL^a=-i\partial_{\theta^a}$, so that $\hat E^2=-\partial_{\theta^a}\partial_{\theta^a}$.
Since the point was arbitrary,
\begin{align}\label{eq:E2-LB}
    \hat E^2 = -\tfrac14\,\nabla^2_{\text{LB}}
    \,.
\end{align}

\subsection{Metric in eigenvalue-eigenframe coordinates}

To convert to $U=VDV^\dagger$ coordinates, write $V^\dagger \dd V = i \theta$, with $\theta$ Hermitian.
Then
\begin{align}\label{eq:dU-V}
    V^\dagger \dd U\, V = \dd D + i [\theta, D]
    \,.
\end{align}
The commutator has entries $[\theta,D]_{ij}=(e^{i\phi_j}-e^{i\phi_i})\,\theta_{ij}$, which vanish on the diagonal.
Inserting~\cref{eq:dU-V} into~\cref{eq:ds^2}, the diagonal and off-diagonal terms do not mix, resulting in
\begin{equation}\label{eq:ds2-VDV}
 \dd s^2=\frac12\sum_k\dd\phi_k^2+\sum_{i<j}4\sin^2\frac{\phi_i-\phi_j}{2}\,|\theta_{ij}|^2
 \,.
\end{equation}
The diagonal entries of $\theta$ do not appear, since they generate the $T^2$ rephasing redundancy of~\cref{sec:geometry}.
The weight $\sin^2\frac{\phi_i-\phi_j}{2}$ vanishes at the alcove walls, reflecting the coordinate singularity noted previously in~\cref{sec:geometry}.

For the off-diagonal entries, expand $\theta$ in the generators $t^k_{(ij)}$ of~\cref{eq:t-generators}.
For $i<j$ this gives $\theta_{ij}=\tfrac12\bigl(\theta^1_{(ij)}-i\theta^2_{(ij)}\bigr)$, and
\begin{equation}\label{eq:ds2-split}
 \dd s^2=\frac12\sum_k\dd\phi_k^2
 +\sum_{i<j}\sin^2\frac{\phi_i-\phi_j}{2}\Bigl[\bigl(\theta^1_{(ij)}\bigr)^2+\bigl(\theta^2_{(ij)}\bigr)^2\Bigr]
 \,.
\end{equation}
The metric is block diagonal.
Its eigenphase block is constant, and its eigenframe block is diagonal in the coframe $\theta^k_{(ij)}$, with coefficients that depend on $\phi$ only.
The volume density is $\rho\propto\prod_{i<j}\sin^2\frac{\phi_i-\phi_j}{2}\propto\Delta(\phi)^2$ times the invariant measure on $V$, in agreement with~\cref{eq:haar}.

The vector fields dual to $\theta^k_{(ij)}$ generate right translations of the eigenframe at fixed eigenphases, $V\mapsto Ve^{i\epsilon\, t^k_{(ij)}}$.
In terms of the operators $\hat E^k_{V,ij}$ of~\cref{sec:casimir}, they are $i\hat E^k_{V,ij}$.
Because they preserve the invariant measure on $V$ and leave $\phi$ unchanged, they are divergence-free with respect to $\rho$ and commute with any function of $\phi$.
With the metric in block-diagonal form, the Laplace--Beltrami operator then separates into an eigenphase part and an eigenframe part,
\begin{equation}\label{eq:LB-split}
 \nabla^2_{\text{LB}}
 =\frac{1}{\Delta^2}\,\nabla_\phi\cdot\bigl(\Delta^2\,\nabla_\phi\bigr)
 -\sum_{i<j}\frac{\bigl(\hat E^{1}_{V,ij}\bigr)^2+\bigl(\hat E^{2}_{V,ij}\bigr)^2}{\sin^2\bigl(\frac{\phi_i-\phi_j}{2}\bigr)}
 \,.
\end{equation}
Here $\nabla_\phi$ is the gradient on the eigenphase plane, taken with respect to the eigenphase block of the metric.

\subsection{Flat eigenphase Laplacian}

We take $\phi_1$ and $\phi_2$ as the independent eigenphases, with $\phi_3=-\phi_1-\phi_2$.
Although the eigenphase block of the metric is constant in these coordinates, the eigenphase part of~\cref{eq:LB-split} contains first-derivative terms, which arise from derivatives of the measure.
These are removed by working with the reduced wave function $\tilde\Phi=\Delta\psi$.
The product rule gives
\begin{equation}\label{eq:similarity}
 \frac{1}{\Delta^2}\nabla_\phi\cdot\bigl(\Delta^2\nabla_\phi \psi\bigr)
 =\frac{1}{\Delta}\Bigl[\nabla^2_{\text{flat}}-\frac{\nabla^2_{\text{flat}}\Delta}{\Delta}\Bigr]\tilde\Phi
 \,,
\end{equation}
where $\nabla^2_{\text{flat}}=\nabla_\phi\cdot\nabla_\phi$ is the flat Laplacian on the eigenphase plane,
\begin{equation}\label{eq:flat-lap}
 \nabla^2_{\text{flat}}
 =\tfrac43\bigl(\partial_1^2+\partial_2^2-\partial_1\partial_2\bigr)
 \,.
\end{equation}
On the reduced wave function, the eigenphase part thus becomes a flat Laplacian plus a potential determined by the Weyl denominator.

This potential is constant.
Applied to the trivial representation, the Weyl character formula~\cref{eq:Schar} shows that the Weyl denominator is itself an $S$-function.
It is consequently an eigenfunction of the flat Laplacian, with eigenvalue $-\Vert\rho_W\Vert^2$, where $\rho_W$ is the Weyl vector.
In the normalization of~\cref{eq:ds^2}, $\Vert\rho_W\Vert^2=4$.

Combining~\cref{eq:E2-LB,eq:similarity}, the eigenphase part of the electric Casimir acts on the reduced wave function as
\begin{equation}\label{eq:E2-radial-app}
 \Delta\,\hat E^2\,\Delta^{-1}\,\tilde\Phi
 =-\tfrac14\bigl(\nabla^2_{\text{flat}}+\Vert\rho_W\Vert^2\bigr)\tilde\Phi
 =\Bigl[\tfrac{1}{3}\bigl(-\partial_1^2-\partial_2^2+\partial_1\partial_2\bigr)-1\Bigr]\tilde\Phi
 \,.
\end{equation}
When multiplied by $2g^2/a$, this is the kinetic term of~\cref{eq:radial}.
As a check, the reduced characters $\Delta\chi_{(p,q)}$ are eigenfunctions of~\cref{eq:E2-radial-app} with eigenvalue $\Cas(p,q)$.

\subsection{Centrifugal term}

The eigenframe part of~\cref{eq:LB-split} follows from the eigenframe block of the metric~\cref{eq:ds2-split}.
In the coframe $\theta^k_{(ij)}$, that block is diagonal, with entries $\sin^2\frac{\phi_i-\phi_j}{2}$.
The inverse metric is likewise diagonal, with entries $1/\sin^2\frac{\phi_i-\phi_j}{2}$ along the dual vector fields $i\hat E^k_{V,ij}$.
Since these vector fields are divergence-free, the eigenframe part of the Laplace--Beltrami operator contains no first-derivative terms and is given by
\begin{equation}\label{eq:LB-frame}
 \nabla^2_V
 =\sum_{i<j}\frac{1}{\sin^2\frac{\phi_i-\phi_j}{2}}\sum_{k=1,2}\bigl(i\hat E^k_{V,ij}\bigr)^2
 =-\sum_{i<j}\frac{\bigl(\hat E^{1}_{V,ij}\bigr)^2+\bigl(\hat E^{2}_{V,ij}\bigr)^2}{\sin^2\frac{\phi_i-\phi_j}{2}}
 \,,
\end{equation}
which is the second term of~\cref{eq:LB-split}.
By~\cref{eq:E2-LB}, its contribution to the electric Casimir is
\begin{equation}\label{eq:E2-frame}
 -\tfrac14\nabla^2_V
 =\sum_{i<j}\frac{\bigl(\hat E^{1}_{V,ij}\bigr)^2+\bigl(\hat E^{2}_{V,ij}\bigr)^2}{4\sin^2\frac{\phi_i-\phi_j}{2}}
 \,.
\end{equation}
This term is the analog of the centrifugal term $\hat L^2/r^2$ that arises when the Laplacian is written in spherical coordinates.
Just as the energy cost of angular dependence grows as $1/r^2$ near the origin, where the angles are undefined, the energy cost of eigenframe dependence grows as $1/\sin^2\frac{\phi_i-\phi_j}{2}$ near the alcove walls, where the eigenframe is undefined.

Since the operator in~\cref{eq:E2-frame} consists of functions of $\phi$ multiplying operators that act on $V$ alone, it commutes with multiplication by $\Delta$ and is unaffected by the similarity transform.
Adding~\cref{eq:E2-frame} to the eigenphase part in~\cref{eq:E2-radial-app} gives the full electric Casimir on the reduced wave function,~\cref{eq:E2-gen}.

Although $\hat E^1_{V,ij}$ and $\hat E^2_{V,ij}$ do not individually preserve right-$T^2$ invariance, the sum of their squares does, so the eigenframe term maps functions on $\GT$ to functions on $\GT$. 
This is consistent with the centrifugal term only acting upon the coset space.
The centrifugal term's action on the flag-manifold harmonics is worked out in~\cref{sec:casimir}.

\section{Derivation of the electric-field matrix elements}
\label{app:electric}

A left translation of $U$ changes both its eigenvalues and its eigenvectors.
We first determine how each changes under an infinitesimal translation and then compute the two contributions to the reduced matrix element in~\cref{eq:Erme}.
The same calculation gives the right electric field with a change in just one factor.

\subsection{Eigenvalue and eigenframe variations}

We work in the interior of the alcove, where the eigenvalues of $U$ are distinct.
Writing $U=VDV^\dagger$, we have
\begin{equation}\label{eq:Ttilde}
 e^{-i\theta T^a}U=V e^{-i\theta\tilde T^a}D V^\dagger
 \,,\qquad \tilde T^a=V^\dagger T^a V \,.
\end{equation}
Let $D+\delta D$ and $V(1-i\theta\,\delta W)$ be the eigenvalue and eigenvector matrices of the translated loop to first order in $\theta$, with $\delta D$ diagonal and $\delta W$ Hermitian.
Expanding the eigendecomposition of the translated loop to the same order gives
\begin{equation}\label{eq:frame-match}
 -i\theta\,\tilde T^a D=\delta D+i\theta[D,\delta W] \,.
\end{equation}
The commutator has vanishing diagonal entries, so the diagonal of~\cref{eq:frame-match} determines the change in the eigenvalues and the off-diagonal entries determine the rotation of the eigenvectors.
The diagonal entries of $\delta W$ are left undetermined by~\cref{eq:frame-match} and correspond to arbitrary changes in the phases of the eigenvectors.
Since the wave function is invariant under these changes, we are free to set the diagonal entries to zero.

Consider a single term in the expansion~\cref{eq:expansion}, suppressing the labels on $\Y$ and $\tilde\Phi$.
By the product rule,
\begin{equation}\label{eq:EL-product}
 \EL^a\left(\Y\,\frac{\tilde\Phi}{\Delta}\right)
 =\Y\,\EL^a\left(\frac{\tilde\Phi}{\Delta}\right)
 +\frac{\tilde\Phi}{\Delta}\,\EL^a\Y \,.
\end{equation}
The first term describes the eigenphase shift and the second the eigenframe rotation.
We project each term onto a final harmonic $\Y^{R'}_{\alpha';I_0'}$ and take spherical components $\hat E_{L,A}=2\Tr(T_A^\dagger\EL)$ as in~\cref{eq:spherical}.

\subsection{Eigenphase shift}

The diagonal entries of~\cref{eq:frame-match} give $\delta\phi_k=-\theta\,\tilde T^a_{kk}$.
Thus, on a function of the eigenphases alone,
\begin{equation}\label{eq:shift}
 \EL^a f=-i\sum_k\tilde T^a_{kk}\,\partial_{\phi_k}f \,.
\end{equation}
We can differentiate with respect to the three phases independently since $\sum_k\tilde T^a_{kk}=0$ ensures that the shift preserves $\sum_k\phi_k=0$.
In the first term of~\cref{eq:EL-product} the derivative acts on both $\tilde\Phi$ and $1/\Delta$, giving
\begin{equation}
 \partial_{\phi_k}\frac{\tilde\Phi}{\Delta}
 =\frac{1}{\Delta}\left(\partial_{\phi_k}
 -\partial_{\phi_k}\log\Delta\right)\tilde\Phi
 =\frac{1}{\Delta}\mathcal D_k\tilde\Phi \,.
\end{equation}
In both terms of~\cref{eq:EL-product} the factors of $1/\Delta$ from the initial and final states cancel the Jacobian $\Delta^2$ in~\cref{eq:haar}.

Both contributions depend on the entries of $\tilde T^a$.
To take spherical components we use
\begin{equation}
 \sum_a 2\Tr(T_A^\dagger T^a)\,\tilde T^a_{ij}
 =\Tr(T_A^\dagger VE_{ji}V^\dagger) \,,
\end{equation}
which follows by expanding the traceless matrix $T_A^\dagger$ in the Cartesian generators.
For the shift we need only the diagonal entries.
Writing $P_k=\ket{k}\bra{k}$, we have
\begin{equation}\label{eq:shift-harm}
 \Tr(T_A^\dagger VP_kV^\dagger)
 =\sum_{J=0,1} T^J_{kk}\,D^{(1,1)}_{AJ}(V) \,,
\end{equation}
where only the two zero-weight generators contribute since $P_k$ is diagonal.
We have already evaluated this matrix element in deriving the loop operator.
Indeed, the very same $VP_kV^\dagger$ multiplies $e^{i\phi_k}$ in $U=\sum_k e^{i\phi_k}VP_kV^\dagger$.

It is useful to write the eigenframe integral in a form that also applies to the rotation term.
Let $n$ and $\nu$ label states of $R$ and $\mathbf8$ whose weights sum to zero.
Then $D^R_{\alpha n}D^{(1,1)}_{A\nu}$ is invariant under $V\mapsto Vt$ for $t\in T^2$.
Using the product decomposition~\cref{eq:Dproduct} and orthonormality~\cref{eq:Y-ortho}, we obtain
\begin{equation}\label{eq:three-harm}
 \sqrt{d_R}\int_{\GT}\dd\mu_{G/T}\,
 \Y^{R'*}_{\alpha';I_0'} D^R_{\alpha n}D^{(1,1)}_{A\nu}
 =\sqrt{\frac{d_R}{d_{R'}}}\sum_\rho
 \cg{R\,\alpha;\,\mathbf8\,A}{R'\,\alpha'}_\rho
 \cg{R\,n;\,\mathbf8\,\nu}{R'\,I_0'}_\rho \,.
\end{equation}
For the eigenphase shift, $n=I_0$ and $\nu=J$ both have zero weight.
The first Clebsch--Gordan coefficient in~\cref{eq:three-harm} is the Wigner--Eckart factor.
Combining the second with~\cref{eq:shift-harm} gives the same coefficients $c_k^\rho$ as in~\cref{eq:ck}, up to a factor of $1/2$.
This factor arises because $\hat X_A=2\Tr(T_A^\dagger\hat X)$, whereas the trace in~\cref{eq:shift-harm} has no factor of two.
The contribution to the reduced matrix element is therefore
\begin{equation}
 -\frac{i}{2}\sum_k c_k^\rho\,\mathcal D_k \,.
\end{equation}

\subsection{Eigenframe rotation}

For $i\ne j$, the off-diagonal entries of~\cref{eq:frame-match} give
\begin{equation}\label{eq:Gamma}
 \delta W_{ij}=-\tilde T^a_{ij}\,\Gamma_{ij}(\phi)
 \,,\qquad
 \Gamma_{ij}(\phi)=\frac{e^{i\phi_j}}{e^{i\phi_i}-e^{i\phi_j}}
 =-\frac12-\frac{i}{2}\cot\frac{\phi_i-\phi_j}{2} \,.
\end{equation}
Since $\Gamma_{ji}^*=\Gamma_{ij}$, $\delta W$ is Hermitian, as required.
The rotation $V\mapsto Ve^{-i\theta\,\delta W}$ acts on the right index of the harmonic.
Expanding $\delta W=\sum_{i\ne j}\delta W_{ij}E_{ij}$ and $E_{ij}=\sum_\mu s^\mu_{ij}T_\mu$ as in~\cref{sec:electric}, we find
\begin{equation}\label{eq:rot-action}
 \EL^a\Y^R_{\alpha;I_0}(V)
 =-\sqrt{d_R}\sum_{i\ne j}\Gamma_{ij}(\phi)\,\tilde T^a_{ij}
 \,\sum_{\mu,n}s^\mu_{ij}
 \bigl(T^\mu_R\bigr)_{nI_0}D^R_{\alpha n}(V) \,.
\end{equation}
As in the eigenphase shift, the coefficient $\tilde T^a_{ij}$ itself depends on the eigenframe.
Its spherical component is
\begin{equation}\label{eq:Tij-harm}
 \Tr(T_A^\dagger VE_{ji}V^\dagger)
 =\frac12\sum_\nu s^\nu_{ji}\,D^{(1,1)}_{A\nu}(V) \,.
\end{equation}

Projecting onto the final harmonic again gives the integral in~\cref{eq:three-harm}.
This time neither right index has zero weight.
Acting on the zero-weight state $I_0$ with $E_{ij}$ can only produce states $n$ with the weight of $E_{ij}$, while the index $\nu$ in~\cref{eq:Tij-harm} carries the weight of $E_{ji}$.
These weights are equal and opposite, so their sum again vanishes.

After removing the Wigner--Eckart factor, the second Clebsch--Gordan coefficient in~\cref{eq:three-harm} combines with the generator matrix element in~\cref{eq:rot-action} to give
\begin{equation}
 \mathcal K^\rho_{ij}=
 \sum_{\mu,\nu,n}s^\mu_{ij}s^\nu_{ji}
 \bigl(T^\mu_R\bigr)_{nI_0}
 \cg{R\,n;\,\mathbf8\,\nu}{R'\,I_0'}_\rho \,.
\end{equation}
The contribution of the rotation to the reduced matrix element is therefore
\begin{equation}
 \mathcal V^L_\rho(\phi)
 =-\frac12\sqrt{\frac{d_R}{d_{R'}}}
 \sum_{i\ne j}\Gamma_{ij}(\phi)\,\mathcal K^\rho_{ij} \,.
\end{equation}
Adding the two contributions gives~\cref{eq:Erme}.

\subsection{Right electric field}

For a right translation $U\mapsto Ue^{-i\theta T^a}$, the order of $D$ and $\tilde T^a$ on the left-hand side of~\cref{eq:frame-match} is reversed,
\begin{equation}
 -i\theta\,D\tilde T^a=\delta D+i\theta[D,\delta W] \,.
\end{equation}
The diagonal entries are unchanged, so the two electric fields produce the same eigenphase shift.
In the off-diagonal entries $e^{i\phi_i}$ replaces $e^{i\phi_j}$ in the numerator of~\cref{eq:Gamma}.
The eigenframe integrals are unchanged and the rotation term follows by replacing $\Gamma_{ij}$ with $\Gamma_{ij}+1$, as in~\cref{eq:GammaR}.

\section{Equivalence to the electric irrep truncation}
\label{app:convergence}

In~\cref{sec:solver} we constructed a truncated Hamiltonian
by evaluating the magnetic potential on a finite grid of
points and performing a discrete Fourier transform.
Since the $S$-functions are electric eigenfunctions, the
electric part of the Hamiltonian is diagonal and its
matrix elements are known exactly.
The magnetic part deserves somewhat more attention.

In principle, one could calculate the matrix elements of
the magnetic potential by integration,
\begin{equation}
 V_{\lambda\lambda'}^{\mathrm{exact}}
 = \frac13\int_{\alc}
 \Sfun_\lambda^*(t)V(t)\Sfun_{\lambda'}(t)\,\dd^2t
 \,.
\end{equation}
Instead, the prescription of~\cref{eq:H-matrix} amounts
to replacing this integral by a finite sum,
\begin{equation}
 V_{\lambda\lambda'}^{\mathrm{sampled}}
 = \frac1{3M^2}\sum_{t\in\gridM}
 \Sfun_\lambda^*(t)V(t)\Sfun_{\lambda'}(t)
 \,.
\end{equation}
The discrete orthogonality relation~\cref{eq:discrete-ortho}
guarantees that the two expressions agree for a constant
potential.
For a general potential, however, multiplication by $V$
can introduce frequencies outside the range resolved by
the grid.
Upon sampling, these frequencies can become
indistinguishable from lower frequencies, a phenomenon
known as \textit{aliasing}.

For the one-plaquette magnetic potential we can
understand why this does not occur.
Multiplication by the potential couples each electric
irrep only to itself and its nearest neighbors on the
lattice of irreps.
Acting on a state retained by the cutoff $p+q\leq M-3$,
the potential can therefore populate discarded states
only in the first layer beyond the cutoff, $p+q=M-2$.
As we show below, the corresponding $S$-functions
vanish identically on the sampling grid.
The two expressions for the matrix elements thus agree
exactly for every pair of retained states.

In this appendix we establish a more general result
for Weyl-invariant trigonometric polynomials, of which
the one-plaquette potential is a special case.
We then show that the sampled Hamiltonian on the full alcove is precisely the projection of the Hamiltonian onto the retained spectral basis (the Galerkin Hamiltonian), and consequently that its eigenvalues are variational upper bounds on the exact energies.

\subsection{Exact integration on the sampling grid}

The mathematical machinery needed to understand
aliasing on the Weyl alcove comes from the theory
of root systems and affine Weyl groups.
In ordinary Fourier analysis, frequencies differing
by an integer multiple of the sampling frequency are
indistinguishable on a uniform grid.
The affine Weyl group plays an analogous role for
the $S$-functions, relating spectral labels whose
corresponding functions agree up to a sign on the
sampling grid.
We briefly introduce the notation and properties
needed below, following~\cite{HrivnakPatera2009}.

The fundamental weights $\omega_1,\omega_2$ in \cref{fig:a2-roots} generate the weight lattice $P$, while the simple roots $\alpha_1,\alpha_2$ generate the root lattice $Q$.
In the $\omega$-basis, $\alpha_1=(2,-1)$ and $\alpha_2=(-1,2)$, so that $\langle\alpha_i,\omega_j\rangle=\delta_{ij}$.
Thus the inner product of any root lattice vector with any weight is an integer.

For a weight $\mu=a\omega_1+b\omega_2$, we call the sum of its two coordinates its \emph{level},
\[
 \mathrm{lev}(\mu)=\langle\mu,\theta\rangle=a+b\,,
\]
where $\theta=\alpha_1+\alpha_2$ is the highest root.
The spectral label $\lambda=(p+1,q+1)$ of the irrep $(p,q)$ therefore has level $p+q+2$, and the cutoff $p+q\le M-3$ is equivalent to $\mathrm{lev}(\lambda)<M$.
For any weight $\nu$, we denote by $\nu^+$ the unique member of its Weyl orbit with both coordinates nonnegative.
We use \cref{eq:Sdef} to define $\Sfun_\nu$ for all $\nu\in P$.

Following Ref.~\cite{HrivnakPatera2009}, let $\widehat W_M=S_3\ltimes MQ$ act on $P$, with $\det$ equal to $\det w$ on
the permutation factor and $+1$ on translations. Its fundamental domain is the
dilated closed alcove $A_M=\{(a,b):a,b\ge0,\ a+b\le M\}$, whose interior
lattice points are exactly $\labM$.

\begin{lemma}[Grid symmetry and aliasing]
\label[lemma]{lem:aliasing}
For every $\nu \in P$ and $t \in \gridM$,
\begin{equation}
    \Sfun_{w\nu}(t) = (\det w)\,\Sfun_\nu(t)
    \quad (w \in S_3),
    \qquad
    \Sfun_{\nu + M\gamma}(t) = \Sfun_\nu(t)
    \quad (\gamma \in Q)
    \,.
\end{equation}
If a reflection in $\widehat W_M$ fixes $\nu$, then
$\Sfun_\nu \equiv 0$ on $\gridM$.
Otherwise, there exist a unique $\lambda \in \labM$
and a sign $\varepsilon(\nu) = \pm1$ such that
$\Sfun_\nu = \varepsilon(\nu)\Sfun_\lambda$ on $\gridM$.
\end{lemma}

\begin{proof}
The first identity is the antisymmetry of \cref{eq:Sdef}. For the second, a
grid point has the form $t=\tfrac1M(s_1,s_2)$, so $Mt\in P$; since $w\gamma\in Q$
and $\langle Q,P\rangle\subseteq\mathbb Z$, every term of \cref{eq:Sdef}
acquires the factor $e^{2\pi i\langle Mw\gamma,t\rangle}=1$. Together,
$\Sfun_{\hat g\nu}=(\det\hat g)\Sfun_\nu$ on $\gridM$ for all
$\hat g\in\widehat W_M$. If a reflection $r$ fixes $\nu$ then
$\Sfun_\nu=\Sfun_{r\nu}=-\Sfun_\nu$ on the grid and the restriction vanishes.
Otherwise $\nu$ is interior to some $\widehat W_M$-alcove, and since $A_M$ is
a fundamental domain the orbit of $\nu$ meets its interior in exactly one
point $\lambda\in\labM$, with $\varepsilon(\nu)=\det\hat g$ for the element
carrying $\nu$ to $\lambda$.
\end{proof}

\begin{theorem}[Exact quadrature]\label{thm:exact}
Let $V$ be an $S_3$-invariant trigonometric polynomial whose weights have
level at most $L$. Then for every $\lambda\in\labM$ and every
$\lambda'\in\labM$ with $\mathrm{lev}(\lambda')\le M-L$,
\begin{equation}\label{eq:exactness}
 \frac1{3M^2}\sum_{t\in\gridM}\Sfun^*_\lambda(t)V(t)\Sfun_{\lambda'}(t)
 =\frac13\int_\alc\Sfun^*_\lambda V\Sfun_{\lambda'}\,\dd^2t .
\end{equation}
\end{theorem}

\begin{proof}
The product $V\Sfun_{\lambda'}$ is a trigonometric polynomial, and is
antisymmetric as the product of an invariant and an antisymmetric function, so
it expands as a finite sum $\sum_\mu d_\mu\Sfun_\mu$ over strictly dominant
$\mu$, with $d_\mu$ its Fourier coefficient at $\mu$. Its weights lie in
$\Omega+S_3\lambda'$, where $\Omega$ is the weight support of $V$, and for
$\nu=w\lambda'+\omega$ in that set the dominant representative satisfies
$\mathrm{lev}(\nu^+)\le\mathrm{lev}(\lambda')+L\le M$.
Indeed, $\mathrm{lev}(\nu^+)=\max_{w'\in S_3}\langle w'\nu,\theta\rangle$,
and $\mathrm{lev}(w'\omega)\le L$ since $\Omega$ is invariant under $S_3$.
Every $\mu$ in the expansion therefore lies in $A_M$. By continuous
orthogonality the right-hand side of \cref{eq:exactness} is $d_\lambda$; by
Lemma~\ref{lem:aliasing} and discrete orthogonality the left-hand side is
$d_\lambda+\sum\varepsilon(\mu)d_\mu$, the sum over $\mu\in\widehat W_M\lambda$
with $\mu\ne\lambda$. If $\mathrm{lev}(\mu)<M$ then $\mu$ is interior to the
fundamental domain $A_M$, as is $\lambda$, so $\mu\in\widehat W_M\lambda$
forces $\mu=\lambda$. If $\mathrm{lev}(\mu)=M$ then $\mu$ lies on the affine
wall $\langle\cdot,\theta\rangle=M$, which is fixed by a reflection of
$\widehat W_M$, and $\Sfun_\mu\equiv0$ on the grid by Lemma~\ref{lem:aliasing}. The
correction sum therefore vanishes.
\end{proof}

Let $X_M$ denote the span of the $S$-functions with labels in $\labM$.

\begin{corollary}[Vanishing aliasing error for the one-plaquette potential]\label{cor:galerkin}
Apart from its constant term, the potential in \cref{eq:H1} has the weights
of $\mathbf3\oplus\bar{\mathbf3}$, all of level at most one, and every
$\lambda'\in\labM$ has level at most $M-1$. Hence \cref{eq:exactness} holds
for every pair in $\labM$, and \cref{eq:H-matrix} is the matrix of the quadratic
form of $H$ on $X_M$ in the orthonormal basis $\Sfun_\lambda/\sqrt3$, the
kinetic block being diagonal and exact.
\end{corollary}

\subsection{Variational bounds}

\begin{proposition}[Monotone upper bounds on the full alcove]\label{prop:variational}
Let $E_n$ be the $n$th eigenvalue of $H$ and $E^M_n$ the $n$th eigenvalue of \cref{eq:H-matrix} on the full alcove.
For each fixed $n$ and all $M$ for which $E^M_n$ is defined,
\[
 E_n\le E^{M+1}_n\le E^M_n,\qquad \lim_{M\to\infty}E^M_n=E_n.
\]
\end{proposition}

\begin{proof}
By Corollary~\ref{cor:galerkin}, the $E^M_n$ are the Rayleigh--Ritz values of $H$ on $X_M$.
The inequalities follow from the min--max principle since $X_M\subset X_{M+1}$.
The $S$-functions form a complete Dirichlet eigenbasis of the kinetic operator~\cite{McCartin2003,KlimykPatera2007}, so their finite linear combinations are dense in its quadratic form domain.
The magnetic potential is bounded at fixed $g>0$, hence the same density holds for $H$ and the Ritz values converge.
\end{proof}

\section{Two plaquettes: maximal-tree walk-through}
\label{app:tree}

\begin{figure}[!h]
\centering
\begin{tikzpicture}[x=2.3cm,y=1.7cm,>=Stealth]
 \foreach \name/\x/\y in {A/0/0,B/0/1,C/1/0,D/1/1,E/2/0,F/2/1}
   \node[circle,fill=white,inner sep=2pt] (\name) at (\x,\y) {$\name$};
 \foreach \u/\v in {A/B,A/C,C/D,C/E,E/F}
   \draw[->,very thick,green!45!black] (\u)--(\v);
 \draw[->,thick,orange!80!black] (B)--(D) node[midway,above] {$X_1$};
 \draw[->,thick,orange!80!black] (D)--(F) node[midway,above] {$X_2$};
\end{tikzpicture}
\caption{A maximal tree (green) for two open plaquettes, rooted at $A$, following~\cite{Creutz:1976ch,Ligterink:2000ug,Grabowska:2024emw,Burbano:2024uvn}. Tree
links are fixed to the identity, while their electric energy survives through
Gauss's law; the two non-tree links (orange) define the loop variables. The
shared tree link $CD$ carries flux from both loops.}
\label{fig:tree}
\end{figure}
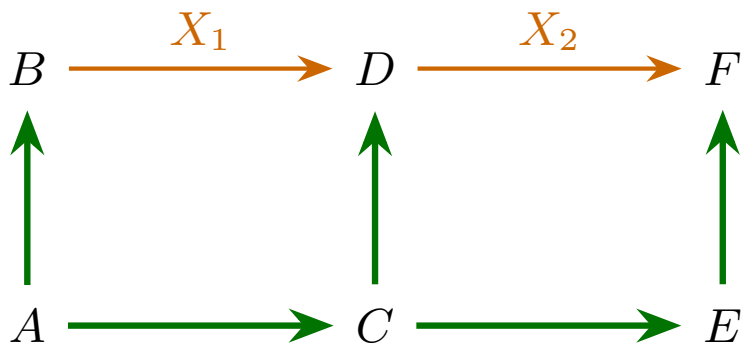

Consider the two open plaquettes in \cref{fig:tree}.
We fix the gauge starting at $A$ and working outwards along the tree.
For a tree link $xy$ directed away from $A$, we choose $\Omega(y)=\Omega(x)U_{xy}$ in \cref{eq:KS-gauge-transformation}.
Each site other than $A$ has a unique parent, so this sets all five tree links to the identity and leaves $\Omega(A)$ arbitrary.

We form a loop by following the tree from $A$ to the start of a non-tree link, traversing the link and returning to $A$ along the tree.
In this gauge the two loop matrices are $X_1=U_{BD}$ and $X_2=U_{DF}$.
They are also the clockwise plaquette products, so the magnetic term of \cref{eq:KS} becomes
\begin{equation}\label{eq:two-HB}
 H_B=\frac{1}{2g^2a}\Tr\bigl(4I-X_1-X_1^\dagger-X_2-X_2^\dagger\bigr).
\end{equation}

On a tree link the left and right fields coincide in this gauge.
We denote their common value by $J_{xy}$ and suppress the color index.
Gauss's law equates the sum of the incoming right fields to the sum of the outgoing left fields at each site.
At $B$ the outgoing link is $BD$, while at $F$ both links are incoming.
This fixes $J_{AB}$ and $J_{EF}$, respectively.
At $E$ we have $J_{CE}=J_{EF}$, and at $D$ we have $J_{CD}+E_{R,1}=E_{L,2}$.
Finally, $J_{AC}=J_{CD}+J_{CE}$ at $C$, giving
\begin{equation}\label{eq:tree-fields}
 J_{AB}=E_{L,1},\qquad
 J_{CD}=E_{L,2}-E_{R,1},\qquad
 J_{EF}=J_{CE}=-E_{R,2},\qquad
 J_{AC}=-E_{R,1}+E_{L,2}-E_{R,2}.
\end{equation}
At the root, $-J_{AB}-J_{AC}=L_1+L_2$ by \cref{eq:L,eq:tree-fields}.
Thus Gauss's law at $A$ requires the two loops to couple to a singlet under \cref{eq:conj}.

We write the electric term of \cref{eq:KS} as $H_E=g^2\mathcal Q/(2a)$.
The two non-tree links contribute $E_1^2+E_2^2$ to $\mathcal Q$, where $E_i^2=E_{L,i}^2=E_{R,i}^2$.
Adding to these the squares of the five fields in \cref{eq:tree-fields} gives
\begin{equation}\label{eq:two-Q}
 \mathcal Q=4E_1^2+6E_2^2-4E^a_{L,2}E^a_{R,1}
 +2E^a_{R,1}E^a_{R,2}-2E^a_{L,2}E^a_{R,2}\,.
\end{equation}
Both $J_{CD}^2$ and $J_{AC}^2$ contribute $-2E^a_{L,2}E^a_{R,1}$.
The last two terms in \cref{eq:two-Q} come entirely from $J_{AC}^2$.

\end{document}